\pdfoutput=1
\documentclass{article}
\usepackage{stfloats}
\usepackage[T1]{fontenc}

\usepackage{microtype}
\usepackage{graphicx}
\usepackage{placeins}
\usepackage{subcaption}
\usepackage{booktabs}
\usepackage{multirow}
\usepackage{colortbl}
\usepackage{xcolor}
\usepackage{hyperref}
\usepackage{url}

\usepackage[preprint]{icml2026}

\usepackage{amsmath}
\usepackage{amssymb}
\usepackage{mathtools}
\usepackage{amsthm}
\usepackage[capitalize,noabbrev]{cleveref}

\definecolor{rowhl}{HTML}{EFF6FF}
\definecolor{rowsub}{HTML}{F8FAFC}
\definecolor{darkgreen}{HTML}{0F766E}
\definecolor{darkred}{HTML}{BE123C}
\definecolor{oahead}{HTML}{3A3A3A}
\definecolor{oacol}{HTML}{D0D0D0}
\newcommand{\oahdr}[1]{\cellcolor{oahead}\textcolor{white}{\textbf{#1}}}

\newcommand{\best}[1]{\textbf{#1}}
\newcommand{\second}[1]{\underline{#1}}
\newcommand{\shikuang}{\textsc{ShiKuang}}
\newcommand{\tshikuang}{\textsc{Text-ShiKuang}}
\newcommand{\amadeusfix}{\textsc{Amadeus}}

\icmltitlerunning{ShiKuang: Autoregressive in Time, Parallel in Polyphony}

\begin{document}

\twocolumn[
  \icmltitle{ShiKuang: Autoregressive in Time, Parallel in Polyphony}

  \icmlsetsymbol{equal}{*}

  \begin{icmlauthorlist}
    \icmlauthor{Zesheng Li}{ucas}
    \icmlauthor{Chengchang Pan}{ucas}
    \icmlauthor{Honggang Qi}{ucas}
  \end{icmlauthorlist}

  \icmlaffiliation{ucas}{School of Computer Science and Technology, University of Chinese Academy of Sciences, China}
  \icmlcorrespondingauthor{Zesheng Li}{lizesheng26@mails.ucas.ac.cn}
  \icmlcorrespondingauthor{Chengchang Pan}{166353314@qq.com}
  \icmlcorrespondingauthor{Honggang Qi}{hgqi@ucas.ac.cn}

  \icmlkeywords{Symbolic Music Generation, Discrete Diffusion, Autoregressive Models, Polyphonic Music, Text-to-MIDI}

  \vskip 0.06in
  \centerline{\footnotesize \textbf{Code:} \url{https://github.com/LIZESHENG13/ShiKuang} \enspace$\cdot$\enspace \textbf{Demo:} \url{https://lizesheng13.github.io/ShiKuang/}}
  \vskip 0.14in
]

\printAffiliationsAndNotice{}

\begin{abstract}
Doubling a melody in unison doubles the number of note-wise decoding steps without adding an onset. We introduce \shikuang{}, which plans each onset autoregressively and generates simultaneous notes in parallel by masked diffusion. A supplied melody or bass guides the first pass, and later passes let sampled notes guide one another. Across four corpora, one pass yields 111.9 notes per second, $4.3\times$ the throughput of REMI with higher mean histogram overlap. With the same temporal backbone, one pass improves consonance over a parallel Transformer by 9.4 percentage points for a supplied melody and 9.6 for a supplied bass. On 500 paired MidiCaps captions, one-pass \tshikuang{} includes every requested instrument in 70.2\% of arrangements, compared with 26.0\% for \mbox{\textsc{Amadeus-S}} in eight passes. \href{https://github.com/LIZESHENG13/ShiKuang}{\textbf{Code}} and \href{https://lizesheng13.github.io/ShiKuang/}{\textbf{audio demos}} are released.
\end{abstract}

\section{Introduction}
\label{sec:intro}

\begin{figure}[t]
  \centering
  \includegraphics[width=0.91\columnwidth]{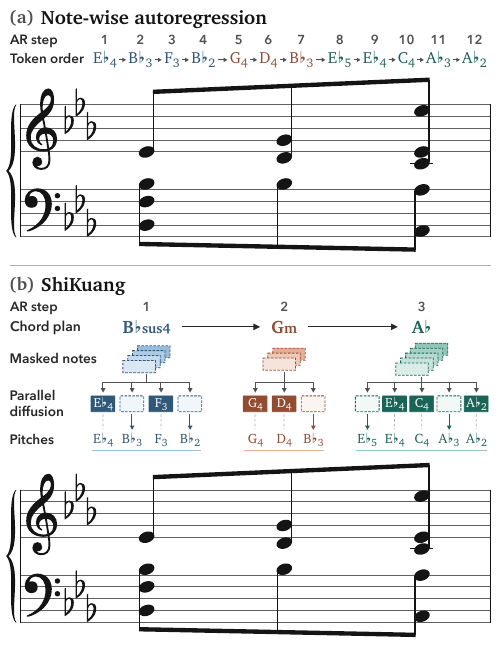}
  \caption{\textbf{Twelve notes, three onsets.} (a) The staff illustrates the decoding order of a note-wise model. (b) \shikuang{} takes one outer autoregressive step per onset, planning the harmony and denoising the attributes of all simultaneous notes in parallel.}
  \label{fig:onsets}
\end{figure}

An arranger can write a bass line under a melody or build a melody over a bass line. In both cases the notes sound together, and the part already on the page guides the choice of the others. A symbolic score records exactly when each note begins and how long it lasts. It leaves open which member of a chord the arranger should write first.

Autoregressive music models impose such an order when they serialize a score into events \citep{huang2018music,huang2020pop}. Much of the work on shorter sequences concerns the attributes of a single note. Compound Word and MMT group attributes at one step \citep{hsiao2021compound,dong2023multitrack}. Nested Music Transformer models dependencies inside each group \citep{ryu2024nested}, and \textsc{Amadeus} uses diffusion to generate attributes in parallel \citep{su2026amadeus}. We ask a complementary question. \emph{Which simultaneous notes should a model generate together?}

Consider the twelve notes in \cref{fig:onsets}. A note-wise decoder takes twelve steps to traverse three onsets. Doubling the melody on another instrument consumes more of the context window even though the timing is unchanged. As the arrangement grows denser, a fixed number of steps covers fewer measures of the same underlying score.

The order also determines which voices can guide a causal decoder. Suppose it reads the middle chord from top to bottom, $G_4\rightarrow D_4\rightarrow \mathrm{B}\flat_3$. A supplied $G_4$ informs both lower notes. A supplied $\mathrm{B}\flat_3$ arrives after both upper notes have been chosen unless the model has a separate way to read ahead. Reversing the order merely swaps which of the two supplied outer voices can guide the other.

We propose to let musical time determine the generation order. Our model, \shikuang{}, is \emph{autoregressive in time and parallel in polyphony}. A temporal planner advances to the next onset and specifies its harmony and note count. A masked diffusion model realizes the plan as a grid of instruments, pitches, and durations. The entire chord then enters the temporal history as a single position.

The name honors Shi Kuang, the blind court music master of ancient Jin renowned for his acute ear and mastery of ensemble harmony. In the \emph{Mencius} (4A.1), Mencius notes that even with Shi Kuang's extraordinary hearing, one cannot tune the five tones without the six pitch standards. Our architecture follows this principle: before sampling any simultaneous notes at an onset, an explicit harmonic plan supplies every voice with a shared tonal reference.

A supplied bass can guide a melody immediately. A sampled bass can do so once the model commits to it. We use conditional mutual information and total correlation to distinguish these two sources of dependence and test them separately by varying the visible voice and the number of denoising passes. We situate this design in the literature on polyphonic sequence modeling in \cref{app:related}.

We make four contributions to symbolic music generation and the evaluation of multitrack arrangements.

\noindent\textbf{(1)}~We combine histogram overlaps across musical attributes to reveal systematic shifts in register even when pitch entropy and consonance remain unchanged.

\noindent\textbf{(2)}~Onset grouping shortens outer sequences by $1.87\times$--$4.24\times$ across five corpora, lifting single-pass speed to 111.9 notes/s ($4.3\times$ REMI) with higher mean overlap.

\noindent\textbf{(3)}~One denoising pass improves melody- and bass-conditioned consonance by 9.4 and 9.6 points over a parallel Transformer with the same temporal backbone.

\noindent\textbf{(4)}~On 500 MidiCaps prompts, our song plan raises full instrument coverage from 26.0\% to 70.2\% over eight-step \textsc{Amadeus-S} at $6.9\times$ single-stream throughput.

\section{Method}
\label{sec:method}

\begin{figure*}[t]
  \centering
  \includegraphics[width=0.8\textwidth]{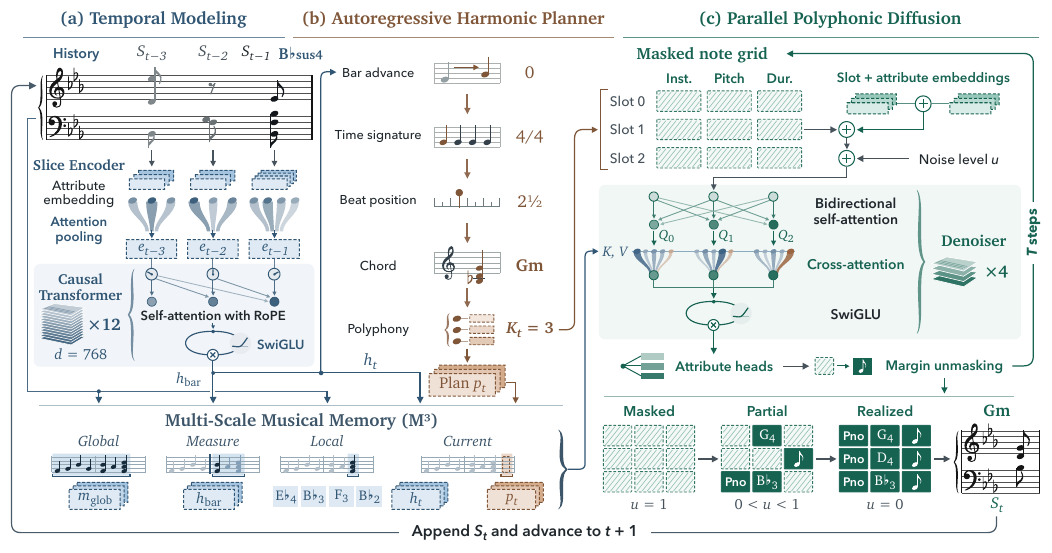}
  \caption{\textbf{From B$\flat$sus4 to G minor in one outer step.} (a) The encoder pools the four notes of the previous chord into one history vector and retains their individual representations in Multi-Scale Musical Memory ($\mathrm{M}^3$). (b) The planner specifies G minor and allocates three rows. (c) The denoiser uses the same memory to fill all nine instrument, pitch, and duration cells. The completed slice $S_t$ supplies both a new history vector for the planner and three individual note vectors for denoising the notes at the following onset.}
  \label{fig:arch}

\end{figure*}

\subsection{Task definition}
Let $X$ be a score of $N$ notes starting at $L$ distinct times $\tau_1<\cdots<\tau_L$. A note specifies its onset, instrument, pitch, and duration. MidiCaps also records velocity. Notes that begin together may end separately, as when a bass sustains through several changes in the upper voices.

We model $p_\theta(X\mid c)$ with an optional caption $c$. For unconditional generation $c$ is empty. In score completion, we observe a subset of the note attributes and generate the rest while preserving every supplied value. A musician may also prescribe a chord progression or restrict which instruments can play in the completed arrangement.

\subsection{Time orders onsets and pitch indexes voices}
\label{sec:structure}
In \cref{fig:arch}, four notes of B$\flat$sus4 precede three notes of G minor. Time orders the two chords unambiguously. Within G minor, $G_4$, $D_4$, and $\mathrm{B}\flat_3$ begin together. We therefore index each voice so that the decoder can freely condition on any arbitrary subset of the supplied notes.

We group all notes starting at $\tau_t$ into a slice $S_t=(z_t,N_t)$. Its header $z_t$ gives the timing, harmony, and note count $K_t$. Row $k$ of the grid $N_t$ contains the attributes of a single note. Sorting by descending pitch puts the melody in the first row and the bass in the last. Both rows are accessible before the decoder makes its first prediction at that onset.

A score with $N=\sum_t K_t$ notes now occupies $L$ temporal positions. Doubling a part at existing onsets enlarges the grids while leaving the length of the temporal context unchanged. The ratio $N/L$ measures the resulting reduction in sequence length relative to one position per note.

\textbf{Capacity and polyphony.}
Each grid holds up to 16 notes. To check how often this choice constrains the representation, we count slices that reach capacity. Neither piano corpus reaches the limit. The fraction is 0.290\% on LakhClean, 0.418\% on SOD, and 0.927\% in the largest corpus, MidiCaps, which contains 107.4 million slices (\cref{app:hardening}).

\subsection{Information available to parallel decoders}
\label{sec:info}
Consider completing G minor above a supplied bass. The bass narrows the choice of both upper pitches, yet choosing one upper pitch may further constrain the other. We quantify these effects under expected log loss. Fix the grid shape and observation pattern. Let $C$ denote shared context, $Y$ the observed cells, and $U=(U_1,\ldots,U_m)$ the attributes that the decoder must jointly predict at the current onset.

\textbf{The value of a supplied voice.}
The optimal expected log loss given $C$ is the conditional entropy $H(U\mid C)$. Giving the decoder access to $Y$ reduces this optimum by
\begin{equation}
\label{eq:visible}
 H(U\mid C)-H(U\mid C,Y)=I(U;Y\mid C).
\end{equation}
The identity concerns the best achievable predictor under each observation pattern. A decoder that encounters the bass last has no access to $Y$ when choosing the upper notes from its prefix. Making the entire observed grid visible gives the decoder access to this information whether the musician supplies a melody or a fixed bass line.

\textbf{The cost of independent draws.}
Even with $Y$ visible, the missing notes can constrain each other. Write $D=(C,Y)$. The best product predictor incurs an excess log loss over the best joint predictor equal to conditional total correlation:
\begin{equation}
\label{eq:tc}
 \mathrm{TC}(U\mid D)=\sum_{j=1}^m H(U_j\mid D)-H(U\mid D).
\end{equation}
Suppose two voices admit just two equally likely pitch pairs, $(a,b)$ and $(a',b')$, with distinct pitches in each voice. The optimal independent predictor assigns probability $1/4$ to each of four pairs. Half its mass falls on combinations the score never uses, at a cost of one bit per pair.

This example suggests two design choices. Training on partially observed grids teaches the model to use a supplied note immediately. Retaining selected predictions between passes lets one sampled pitch inform another. In the example, retaining $a$ makes $b$ certain. In general, the attainable gain depends on which cells become visible and how accurately the model estimates their conditionals (\cref{app:info}).

\subsection{Autoregressive planning across onsets}
Let $H_t=(S_{<t},c)$ denote the history and optional caption. At each onset, we first predict a plan and then generate the notes that realize it. This gives the factorization
\begin{equation}
\label{eq:factorization}
 p_\theta(S_{1:L}\mid c)=\prod_{t=1}^L
 \underbrace{p_\theta(z_t\mid H_t)}_{\text{plan the onset}}
 \underbrace{p_\theta(N_t\mid H_t,z_t)}_{\text{realize the notes}} .
\end{equation}
The two factors operate on distinct time scales: the planner advances once per onset, whereas the denoiser can run several refinement passes before the next onset begins. Throughout, $T$ denotes this inner pass budget.

A plan can couple notes even in a single pass. For instance, changing the planned chord changes the distribution of every pitch. Marginalizing over the shared chord thus induces dependence even when the decoder samples cells independently given the planned chord and the history.

\textbf{Encoding history (\cref{fig:arch}a).}
We sum attribute and pitch-class embeddings into note vectors $v_{t,k}$. A learned attention query pools them into a summary, which we combine with the header embedding to form $e_t$. A causal Transformer with rotary embeddings \citep{su2024roformer} processes $(e_{\mathrm{SOS}},e_1,\ldots,e_{L-1})$ to produce the history states $h_t$.

\textbf{Predicting the plan (\cref{fig:arch}b).}
Starting from $h_t$, a small autoregressive head predicts each field in turn:
\[
 \Delta\mathrm{bar}_t \to \mathrm{meter}_t \to
 \mathrm{beat}_t \to \mathrm{chord}_t \to K_t .
\]
MidiCaps inserts tempo after meter, and the bar field also serves to terminate the score. Within each bar, we mask positions at or before the previous onset. The planner passes the header embedding $p_t$ and row count $K_t$ to the denoiser. To capture harmonic motion beyond the next onset, separate heads also predict upcoming chords across multiple future horizons, averaged into cross-entropy $\mathcal L_{\mathrm{fut}}$.

\textbf{Multi-Scale Musical Memory ($\mathrm{M}^3$).}
The planner needs a compact history, whereas a new voice may follow any note in the preceding chord. In the four-to-three transition in \cref{fig:arch}, the closest predecessor can change rows. We retain the individual note vectors alongside the pooled state in a unified memory indexed across four musical scales:
\begin{equation}
\label{eq:memory}
 M_t=\big[
 \underbrace{m_{\mathrm{glob},t}}_{\text{piece}},
 \underbrace{h_{\mathrm{bar}(t)}}_{\text{measure}},
 \underbrace{v_{t-1,0:K_{t-1}}}_{\text{previous notes}},
 \underbrace{h_t,p_t}_{\text{current}}
 \big].
\end{equation}
Learned embeddings identify each source and the row of each previous note. The bar anchor stores the causal state at the first onset of the measure. A multilayer perceptron maps the running instrument proportions, active roster, and pitch-class histogram to $m_{\mathrm{glob},t}$. A learned gate also feeds this profile into each new step of the outer Transformer.

\subsection{Parallel diffusion within an onset}
\textbf{From a plan to a voicing (\cref{fig:arch}c).}
For G minor the denoiser predicts nine cells, one for each combination of three voices and three attributes. We embed the visible value or mask, row, attribute type, and noise level $u_t$. Each block exchanges information across the grid by bidirectional self-attention, reads $M_t$ by cross-attention, and applies a SwiGLU layer. Separate output heads map the resulting states to the corresponding attribute distributions.

\textbf{Training for both generation and completion.}
With probability $p_{\mathrm{full}}$ we mask the entire grid for generation given the plan and memory. Otherwise we draw $u_t$ uniformly on $[u_{\min},1]$ and mask cells independently with probability $u_t$, ensuring at least one target. For full masks $u_t=1$. We weight the cross-entropy $\ell_{tka}$ of each masked cell in batch $\mathcal B$ by inverse noise level \citep{sahoo2024simple}:
\begin{equation}
\label{eq:diff}
 \mathcal L_{\mathrm{diff}} =
 \frac{\sum_{(t,k,a)\in\mathcal B} u_t^{-1}\ell_{tka}}
 {\sum_{(t,k,a)\in\mathcal B} u_t^{-1}} .
\end{equation}
We combine this with mean header cross-entropy $\mathcal L_{\mathrm{hdr}}$ and the auxiliary loss for future chord prediction:
\begin{equation}
\label{eq:loss_uncond}
 \mathcal L=\mathcal L_{\mathrm{diff}}+
 \lambda_{\mathrm{hdr}}\mathcal L_{\mathrm{hdr}}+\lambda_{\mathrm{fut}}\mathcal L_{\mathrm{fut}} .
\end{equation}

Full and partial masks expose the same network to different tasks. With all values hidden, the model must distribute the planned chord across instruments and registers. With a visible pitch but a masked duration, it learns how long that pitch should sound given the other voices. At inference the musician determines which of these values stay fixed.

\textbf{Turning predictions into context.}
On pass $s$ of $T$, we draw a top-$p$ candidate for each of the $m$ open cells. For each cell we subtract the second largest predicted probability from the largest. We retain the $\lceil m/(T-s+1)\rceil$ candidates with the widest margins and expose them to every remaining cell on the next pass (\cref{alg:sample}).

One pass fills every open cell independently given the same context. With multiple passes, the cells that remain open can respond to earlier draws. Once $G_4$ and $\mathrm{B}\flat_3$ are visible in \cref{fig:arch}c, the conditional distribution for $D_4$ incorporates the pitches of both the melody and the bass.

\textbf{Control at inference.}
A fixed melody occupies row zero (C1) and a fixed bass occupies row $K_t-1$ (C4). We keep these cells visible throughout sampling. A chord progression sets the header chord (C2), while an ensemble restricts the instrument vocabulary (C3). The same checkpoint supports all four controls without task-specific fine-tuning.

\subsection{From a caption to a song plan}
A caption may request a cello that enters many bars into a piece. To represent this requirement before the first note, \tshikuang{} uses two learned queries over frozen Flan-T5 embeddings \citep{chung2024flant5}. They predict the instrument roster and the pitch-class distribution of pitched notes. Their joint representation replaces the running global profile in $\mathrm{M}^3$, while each temporal layer retains direct access to the individual caption tokens.

We derive both targets from the MIDI window. The additional term $\lambda_{\mathrm{plan}}\mathcal L_{\mathrm{plan}}$ in \cref{eq:loss_uncond} combines binary cross-entropy for instrument presence with categorical cross-entropy for pitch classes. Random caption dropout trains the same network to predict with and without text. Classifier-free guidance amplifies the difference between these predictions at inference \citep{ho2022cfg}. Full training and inference settings appear in \cref{tab:app_hparams}.

\section{Experiments}
\label{sec:exp}
\begin{table*}[t]
  \centering
  \caption{\textbf{Unconditional generation across four corpora.} Four-seed mean overlap ($\mathrm{OA}_{\mathrm{Avg}}\!\uparrow$, $4{\times}64$), joint Fr\'echet distance ($\mathrm{FMD}\!\downarrow$, $N{=}256$, \cref{app:hardening}), and 4-corpus mean speed ($\mathrm{Spd}\!\uparrow$, notes/s, $B{=}1$; \cref{fig:frontier}a, \cref{app:full_tables}).}
  \label{tab:grandslam}
  \vspace{3pt}
  \setlength{\tabcolsep}{3.4pt}
  \setlength{\aboverulesep}{0pt}\setlength{\belowrulesep}{0pt}
  \setlength{\extrarowheight}{1.3pt}\renewcommand{\arraystretch}{1.15}
  \scriptsize
  \resizebox{\textwidth}{!}{%
  \begin{tabular}{ll cc cc cc cc >{\columncolor{oacol}}c c >{\columncolor{oacol}}c}
    \toprule
    \multirow{2}{*}{\textbf{Model}} & \multirow{2}{*}{\textbf{Venue}} & \multicolumn{2}{c}{\textbf{SOD (Orchestral)}} & \multicolumn{2}{c}{\textbf{LakhClean (Band)}} & \multicolumn{2}{c}{\textbf{POP909 (Piano)}} & \multicolumn{2}{c}{\textbf{Pop1k7 (Piano)}} & \multicolumn{3}{c}{\textbf{4-Dataset Mean}} \\
    \cmidrule(lr){3-4}\cmidrule(lr){5-6}\cmidrule(lr){7-8}\cmidrule(lr){9-10}\cmidrule(lr){11-13}
    & & $\mathrm{OA}_{\mathrm{Avg}}\!\uparrow$ & FMD$\downarrow$ & $\mathrm{OA}_{\mathrm{Avg}}\!\uparrow$ & FMD$\downarrow$ & $\mathrm{OA}_{\mathrm{Avg}}\!\uparrow$ & FMD$\downarrow$ & $\mathrm{OA}_{\mathrm{Avg}}\!\uparrow$ & FMD$\downarrow$ & \oahdr{OA\textsubscript{Avg}$\!\uparrow$} & FMD$\downarrow$ & \oahdr{Spd$\uparrow$} \\
    \midrule
    \emph{Real vs. real} & --- & \emph{0.9157} & --- & \emph{0.9105} & \emph{2.75} & \emph{0.9559} & \emph{2.66} & \emph{0.9150} & \emph{1.08} & \emph{0.9243} & --- & --- \\
    \midrule
    REMI & ACM MM'20 & 0.8630 & 6.44 & \best{0.8860} & 8.65 & 0.8876 & \best{3.36} & 0.9108 & \best{1.06} & 0.8869 & \best{4.88} & 26.2 \\
    Compound Word & AAAI'21 & 0.8653 & 10.67 & 0.8693 & 8.10 & 0.8601 & 26.88 & 0.8357 & \second{1.88} & 0.8576 & 11.88 & 64.1 \\
    MMT & ICASSP'23 & 0.8261 & 13.75 & 0.8348 & 178.7 & 0.7950 & 28.00 & 0.7627 & 6.29 & 0.8046 & 56.68 & 69.0 \\
    NMT & ISMIR'24 & 0.8830 & 21.67 & \second{0.8828} & 37.66 & 0.9078 & 7.80 & 0.8503 & 8.12 & 0.8810 & 18.81 & 55.0 \\
    \midrule
    \amadeusfix{} ($T{=}5$) & ACL'26 & 0.8457 & 67.82 & 0.8497 & 48.01 & 0.8898 & 29.27 & 0.9002 & 2.56 & 0.8713 & 36.92 & 29.9 \\
    \amadeusfix{} ($T{=}3$) & ACL'26 & 0.8339 & 65.11 & 0.8244 & 54.51 & 0.8906 & 105.4 & 0.8365 & 4.40 & 0.8464 & 57.35 & 42.3 \\
    \amadeusfix{} ($T{=}1$) & ACL'26 & 0.8264 & 319.5 & 0.7987 & 113.3 & 0.8865 & 223.4 & 0.8206 & 8.22 & 0.8331 & 166.1 & 71.4 \\
    \midrule
    \textbf{\shikuang{} ($T{=}4$)} & \textbf{Ours} & \second{0.8944} & \best{3.44} & 0.8677 & 9.57 & \best{0.9195} & \second{7.28} & \best{0.9127} & 1.97 & \best{0.8986} & 5.57 & 69.4 \\
    \textbf{\shikuang{} ($T{=}2$)} & \textbf{Ours} & \best{0.9000} & \second{3.62} & 0.8658 & \best{6.14} & 0.9133 & 8.21 & 0.9064 & 2.88 & \second{0.8964} & 5.21 & \second{88.0} \\
    \textbf{\shikuang{} ($T{=}1$)} & \textbf{Ours} & 0.8924 & 4.36 & 0.8615 & \second{6.33} & \second{0.9145} & 7.68 & \second{0.9123} & 2.36 & 0.8952 & \second{5.18} & \best{111.9} \\
    \bottomrule
  \end{tabular}}
\end{table*}

\subsection{Benchmarks and evaluation metrics}

\begin{figure*}[t]
\centering
\includegraphics[width=\textwidth]{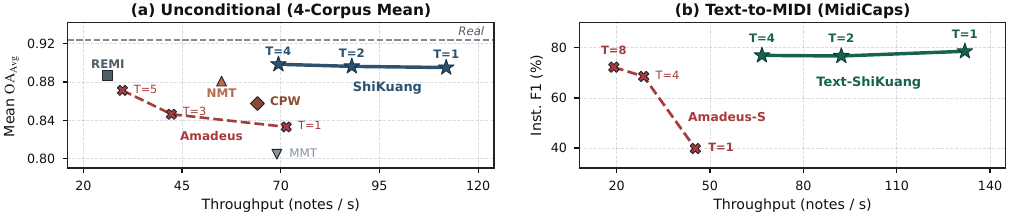}
\caption{\textbf{Fidelity and throughput.} (a) Four-corpus mean OA versus throughput. (b) Instrument F1 versus throughput on 200 shared MidiCaps captions. Both panels report single-stream throughput ($B=1$) in notes per second for each decoding budget.}
\label{fig:frontier}
\end{figure*}

We evaluate orchestral music on SOD, band arrangements on LakhClean, and piano music on POP909 and Pop1k7. REMI~\citep{huang2020pop} serializes individual events. Compound Word~\citep{hsiao2021compound} and MMT~\citep{dong2023multitrack} group attributes by note. NMT~\citep{ryu2024nested} predicts attributes in a nested sequence, while \textsc{Amadeus}~\citep{su2026amadeus} uses diffusion within a compound token. We use the same data splits and comparable parameter counts for each corpus (\cref{app:audit}).

\textbf{Distributional fidelity.}
Transpose every note of a piece up one octave. The ensemble now plays in a different register, yet pitch entropy, pitch classes, and consonance are unchanged \citep{dong2020muspy,wu2020jazz,su2026amadeus}. To detect such shifts we compare the mass shared by generated and reference histograms, which we call the overlapping area (OA) for that musical attribute.

\begin{figure}[!b]
\centering
\includegraphics[width=\columnwidth]{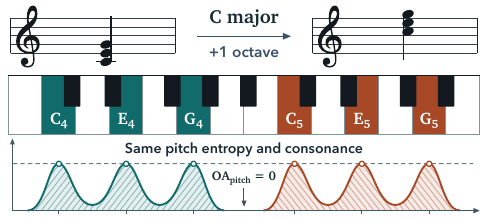}
\caption{\textbf{Same harmony, different register.} An octave shift preserves pitch entropy and consonance. The two C major triads have no absolute pitches in common, so $\mathrm{OA}_{\mathrm{pitch}}=0$.}
\label{fig:register}
\end{figure}

For the two triads in \cref{fig:register}, pitch-class OA is one and absolute-pitch OA is zero. This distinction matters at corpus scale: a model can preserve the overall harmonic distribution while systematically shifting a voice into a register rarely used by that instrument in real scores.

On SOD, REMI and four-step \shikuang{} approach the reference consonance of 0.9254 at 0.9096 and 0.9111, while their absolute-pitch overlaps are 0.881 and 0.915 and their duration overlaps are 0.825 and 0.886. We average OA over pitch class, absolute pitch, duration, onset size, and instrument, omitting instrument for piano. Because marginal histograms alone can miss cross-feature drift, we also report Fr\'echet musical distance (FMD) over standardized multivariate musical features (\cref{app:audit,app:hardening}).

\subsection{Unconditional generation across corpora}
\textbf{Throughput and fidelity.}
At one pass per onset, \shikuang{} averages 111.9 notes/s across four corpora, versus 26.2 notes/s for REMI, the strongest baseline in mean OA. At $4.3\times$ the throughput, \shikuang{} exceeds REMI in mean overlap (0.8952 versus 0.8869) with comparable FMD (5.18 versus 4.88), far below every competing unconditional baseline (\cref{tab:grandslam,fig:frontier}).

The number of notes a single temporal step can emit varies with the arrangement. Pop1k7 averages 1.87 notes per onset, LakhClean 3.60, and MidiCaps 4.24 (\cref{tab:app_datasets}). One-step decoding produces 89.3 notes/s on Pop1k7 and 132.8 on LakhClean. The compression ratio counts temporal positions, whereas measured speed also reflects the cost of predicting the header and filling the grid at each onset.

\textbf{Effect of the denoising budget.}
Varying the inference budget on the same checkpoints yields a clean quality--speed trade-off. Four passes achieve the top mean overlap (0.8986) at 69.4 notes/s ($2.6\times$ REMI), leading both piano corpora and SOD FMD (3.44), while two passes lead SOD overlap (0.9000) and LakhClean FMD (6.14).

\textbf{Sampling variability.}
Across four sampling seeds ($N{=}256$), pooled SOD overlap reaches 0.9164 in four passes and 0.9126 in one, versus 0.8884 for REMI (bootstrap $p=0.0015$ and $0.0020$, \cref{tab:app_hardening_ci}). To separate fidelity from sequence reuse, \cref{tab:app_higher_order} also reports chord transitions, timing, recurrence, and exact matches to training sequences of 12 or 16 melodic intervals.

On LakhClean, REMI and NMT exceed \shikuang{} in pooled OA (0.9173 and 0.9177 versus 0.8917), yet two-step \shikuang{} cuts FMD to 6.14 versus 8.65 for REMI and 37.66 for NMT (30.0\% 12-gram overlap), separating marginal rates from joint cross-feature fidelity.

On SOD, four passes minimize FMD at 3.44 while two maximize overlap at 0.9000; both share identical weights, letting extra passes refine masked cells, whereas \textsc{Amadeus} drops monotonically from $T{=}5$ to $T{=}1$ (mean OA 0.8713 to 0.8331; FMD 36.92 to 166.1).

\subsection{Text-conditioned ensemble generation}

An arrangement can omit a requested instrument or add an unrequested one. We measure both outcomes separately on paired MidiCaps prompts against \textsc{Amadeus-S} as the reference baseline for text-conditioned music.

\textbf{Ensemble coverage.}
On 500 captions, one-step \tshikuang{} includes every requested instrument in 351 arrangements, compared with 130 for the eight-step \textsc{Amadeus-S} (\cref{tab:paired}). Precision changes from 82.2\% to 75.8\% as coverage rises. Instrument F1 accounts for both omissions and additions and improves from 73.4 to 78.4 (paired bootstrap $p<10^{-4}$). Across 1,000 prompts, F1 ranges from 78.66 to 79.71 across budgets (\cref{tab:app_midicaps_scale}).

\textbf{Musical attributes.}
On the same captions, one-step decoding improves time signature accuracy from 95.4\% to 97.4\% ($p=0.006$) and full-piece key accuracy from 61.4\% to 67.4\% ($p=0.021$). Predicted tempo falls within 10 BPM of the target in 79.6\% of pieces versus 73.0\% ($p=0.0018$).

\textbf{Inference efficiency.}
One-step \tshikuang{} yields 131.9 notes/s at $B{=}1$ ($6.9\times$ \textsc{Amadeus-S} at 19.1; \cref{fig:frontier}b, \cref{tab:midicaps}) and 3,487 notes/s batched ($13.2\times$ at 264). On paired prompts, both score 91.0 F1 on 1--2 instruments, while 3--4 rise from 70.9 to 84.1 (\cref{tab:app_midicaps_scale}).

\begin{table}[!t]
\centering
\caption{\textbf{Control on 500 paired MidiCaps prompts.} Time signature (CTS), tempo within 10 BPM (TBT), key (CK), full coverage, precision, F1 (\%), and single-stream speed ($B{=}1$, notes/s).}
\label{tab:paired}
\vspace{3pt}
\setlength{\tabcolsep}{1.8pt}
\setlength{\aboverulesep}{0pt}\setlength{\belowrulesep}{0pt}
\setlength{\extrarowheight}{1.4pt}\renewcommand{\arraystretch}{1.22}
\footnotesize
\resizebox{\columnwidth}{!}{%
\begin{tabular}{lrrrrrr >{\columncolor{oacol}}r}
\toprule
Model & CTS & TBT & CK & Cov. & Prec. & F1 & \oahdr{Spd$\uparrow$}\\
\midrule
\textsc{Amadeus-S} ($T{=}8$) & 95.4 & 73.0 & 61.4 & 26.0 & \best{82.2} & 73.4 & 19.1\\
\tshikuang{} ($T{=}4$) & \best{97.4} & \best{79.6} & 64.6 & 60.4 & 77.6 & 78.1 & 66.7\\
\tshikuang{} ($T{=}1$) & \best{97.4} & \best{79.6} & \best{67.4} & \best{70.2} & 75.8 & \best{78.4} & \best{131.9}\\
\bottomrule
\end{tabular}}
\end{table}

\section{Analysis}
\label{sec:analysis}
\subsection{Conditioning direction and voice order}
A decoder that visits notes in descending pitch order sees the melody first and the bass last. We test the consequence of this ordering by swapping the supplied voice and measuring the consonance of the generated parts (\cref{eq:visible}).

\begin{figure*}[t]
\centering
\includegraphics[width=1\textwidth]{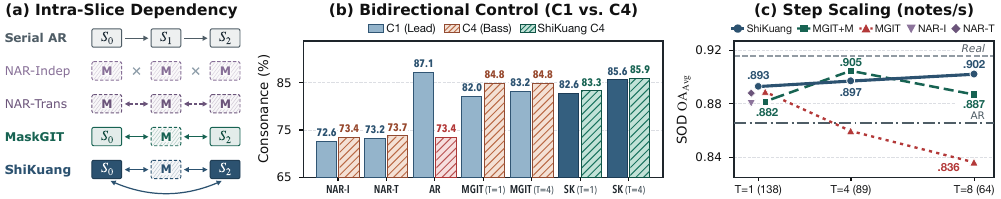}
\caption{\textbf{Conditioning direction and decoding order.} (a) Dependencies within an onset. (b) Consonance between generated notes and a fixed top (C1) or bottom (C4) voice on SOD (MaskGIT uses margin sampling at $T=1$ and $T=4$). (c) Distributional overlap and single-stream speed (notes/s) at three sampling budgets. See \cref{tab:app_paradigm_full} for the full comparison at matched model capacity on SOD.}
\label{fig:directions}
\end{figure*}

\textbf{Controlled decoder comparison.}
We match the SOD backbone, planner, memory, and training budget across five decoders (127.1--127.7M parameters) and time each over 20 seeds (\cref{tab:app_paradigm_full}). Evaluating serial and parallel predictors, MaskGIT~\citep{chang2022maskgit}, and masked diffusion on 32 held-out pieces (\cref{fig:directions}), we compare consonance within each task because C1 predicts the onset note count whereas C4 conditions on that count directly as input.

\begin{figure*}[!b]
\centering
\includegraphics[width=1\textwidth]{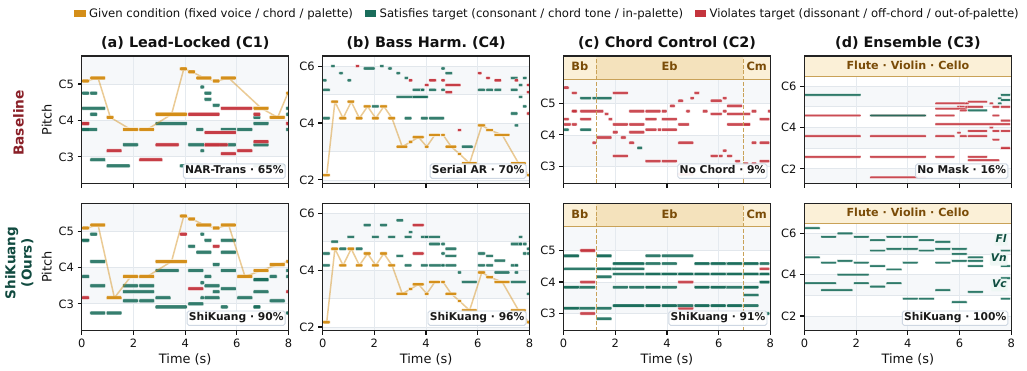}
\caption{\textbf{Zero-shot control on paired eight-second SOD excerpts.} Gold marks the target. Teal and red indicate whether each generated note meets the panel criterion. Panels (a,b) score consonance with a supplied voice, (c) chord membership, and (d) instrument membership. Percentages describe the displayed excerpts. For aggregate results across pieces, see \cref{tab:zeroshot,tab:app_paradigm_full}.}
\label{fig:examples}
\end{figure*}

\textbf{Melody and bass conditioning.}
Serial decoding reaches 87.1\% consonance when given the melody and 73.4\% when given the bass. Four-pass \shikuang{} reaches 85.6\% and 85.9\%, respectively. Its largest gain, 12.5 percentage points, occurs when the supplied voice comes last in the serial pitch order at each onset (\cref{fig:examples}a,b).

\begin{figure*}[t]
\centering
\includegraphics[width=1\textwidth]{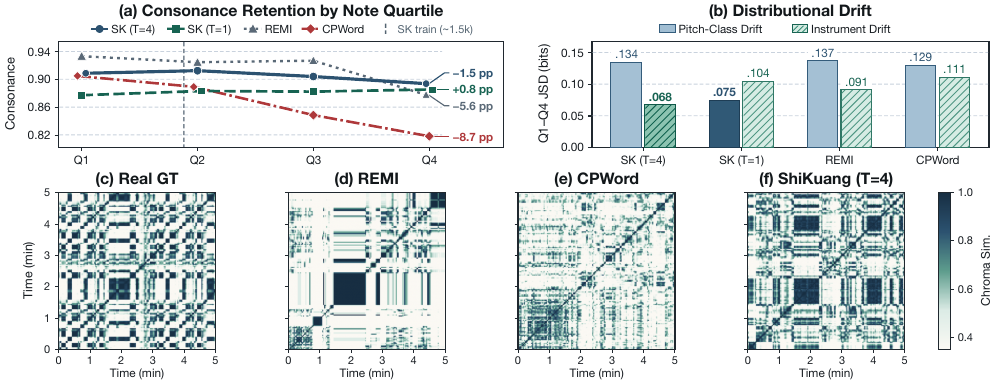}
\caption{\textbf{Musical continuity over 4,096 notes on SOD.} (a) Consonance by note quartile. (b) First-to-last quartile divergence in pitch class and instrumentation. (c--f) Chroma self-similarity for four five-minute excerpts on a shared scale. Dark off-diagonal blocks mark similar pitch-class profiles at different points in the music. All four matrices use the same two-second windows and color limits.}
\label{fig:horizon}
\end{figure*}

\textbf{Single-pass conditioning.}
At 137.6 notes/s, one-pass diffusion reaches 82.6\% with the melody and 83.3\% with the bass, versus 73.2\% and 73.7\% for the matched parallel Transformer at 140.2 notes/s. These gains of 9.4 and 9.6 percentage points thus arise before any newly sampled note can inform another voice within the same onset.

Both systems preserve the supplied notes exactly. We therefore evaluate the intervals formed with the generated notes. A second implementation of the parallel baseline that exposes fixed cells through attention yields 72.8\% and 73.1\%, close to the scores obtained by overwriting predictions. This comparison separates exact preservation from the ability to harmonize with a supplied outer voice.

\subsection{Iterative denoising and sampling order}
Without a supplied voice, later passes condition on notes locked in earlier passes (\cref{eq:tc}), lifting SOD consonance from 0.8698 to 0.9177 over four passes. Overwriting revealed cells drops consonance to 0.7915 and overlap from 0.8970 to 0.7780, while locking brings mean instruments from 16.92 to 3.03, close to the 3.19 reference (\cref{tab:app_sampling}).

\textbf{Separating sampling from training.}
Switching to margin selection alone lifts four-pass MaskGIT overlap from 0.8595 to 0.9045, though its C1/C4 control improves little from $T=1$ to $4$ (\cref{fig:directions}b). Under the same margin rule, \shikuang{} reaches 0.8970 with higher consonance (0.9177 versus 0.9061), climbs to 0.9021 at $T=8$ versus 0.8868 for MaskGIT, and reaches 0.8903 at $T=2$ when sampling with Gumbel-perturbed margins (\cref{tab:app_sampling}).

\subsection{Harmonic and instrumental planning}
\textbf{Onset-level harmony.}
The chord field raises membership in the requested triad from 31.6\% to 70.1\% and one-pass consonance from 0.7556 to 0.8640. At four passes, retaining individual notes lifts consonance from 0.8972 to 0.9055, and adding the bar-start anchor reaches 0.9154. Adding the global profile, future chord targets, and full-mask training brings overlap to 0.8970 (\cref{tab:effects,tab:ablations}).

\textbf{Piece-level instrumentation.}
At 3,000 updates, the song plan lifts coverage from 5.5\% to 48.5\% and F1 from 23.9 to 54.4; guidance ($w=1.5$) reaches 54.0\% and 66.0 (\cref{tab:effects}). At 10,000 updates, zeroing the plan while keeping text attention drops F1 from 78.6 to 29.6 and coverage from 67.0\% to 7.5\%, missing late entries. On 200 captions, raising guidance from $w=1.0$ to $2.0$ lifts F1 from 71.3 to 84.8 and key accuracy from 30.0\% to 61.5\% (\cref{tab:app_sampling}).

\begin{table}[!t]
\centering
\caption{\textbf{Planning and memory ablations.} Cumulative additions after 4,000 updates on SOD and 3,000 on MidiCaps, up to the full SOD model. See \cref{tab:ablations} for the full breakdown.}
\label{tab:effects}
\vspace{2pt}
\renewcommand{\arraystretch}{1.06}\small\setlength{\tabcolsep}{2pt}
\begin{tabular*}{\columnwidth}{@{\extracolsep{\fill}}lrr@{}}
\toprule
SOD & Cons. ($T=1$) & Cons. ($T=4$) \\
\midrule
Base model & 0.7556 & 0.8837 \\
+ Chord plan & 0.8640 & 0.8972 \\
+ Previous notes & 0.8600 & 0.9055 \\
+ Bar anchor & 0.8624 & 0.9154 \\
+ Global, future, full-mask & 0.8698 & 0.9177 \\
\midrule
MidiCaps & Coverage (\%) & Instrument F1 \\
\midrule
Base with initial event loss & 5.5 & 23.9 \\
+ Song plan & 48.5 & 54.4 \\
+ Guidance ($w=1.5$) & 54.0 & 66.0 \\
\bottomrule
\end{tabular*}
\end{table}

\subsection{Local responses to musical constraints}
In \cref{fig:examples}a,b, \shikuang{} raises consonance from 65\% to 90\% over the parallel Transformer for a fixed melody and from 70\% to 96\% over serial decoding for a fixed bass.

In (c), conditioning lifts chord adherence from 9\% to 91\% as the target shifts from B$\flat$ to E$\flat$ to C minor, while (d) restricts the ensemble to flute, violin, and cello. Across 32 pieces per corpus, locking preserves 100\% of supplied melody notes and vocabulary masking strictly enforces the target palette on both multi-track corpora; under time-varying chords, triad membership reaches 73.4\% on SOD, 78.8\% on POP909, and 75.4\% on Pop1k7 (\cref{tab:zeroshot}).

\subsection{Musical continuity beyond the training window}
We generate 32 long-horizon SOD pieces of 4,096 notes per model. Four-pass \shikuang{} averages 8.7 minutes per piece, finishing all 32 scores in 219s ($5.0\times$ faster than REMI at 1,097s; 121s or $9.1\times$ in one pass) while leading Q4 consonance (0.894, $-1.5$ pp from Q1 versus $-5.6$ for REMI and $-8.7$ for Compound Word; \cref{fig:horizon}a), and one pass rises from 0.877 to 0.885. First-to-last JSD is lowest for \shikuang{} at 0.068 bits for instruments ($T{=}4$) and 0.075 for pitch classes ($T{=}1$, \cref{tab:app_hardening_ci,tab:quartiles}).

\begin{table}[!b]
\centering
\vspace{-3pt}
\caption{\textbf{Blinded listening judgments.} A averages 94 human ratings and eight ratings per model per system (1--5). B and C report votes with totals in the headers. In C, a model vote requires the same winning arrangement in both presentation orders.}
\label{tab:listeners}
\vspace{1pt}
\renewcommand{\arraystretch}{0.89}\footnotesize\setlength{\tabcolsep}{1pt}
\begin{tabular*}{\columnwidth}{@{\extracolsep{\fill}}lrrrr@{}}
\toprule
System (steps) & Human & Neon & Astra & Qwen \\
\midrule
\multicolumn{5}{@{}l}{\emph{A. Overall quality on SOD}}\\
Reference & 4.074 & 3.625 & 3.875 & 4.250 \\
\shikuang{} (1) & \textbf{4.032} & \textbf{3.875} & \textbf{3.750} & 3.875 \\
\shikuang{} (4) & 3.947 & 3.375 & \textbf{3.750} & \textbf{4.125} \\
REMI & 3.840 & 3.250 & 3.500 & 4.000 \\
\textsc{Amadeus} (1) & 3.160 & 1.250 & 2.625 & 3.750 \\
\midrule
\emph{B. Caption choices} & 188 & 30 & 30 & 30 \\
\tshikuang{} (1) & \textbf{95} & 13 & 14 & \textbf{14} \\
\textsc{Amadeus-S} (8) & 72 & \textbf{17} & \textbf{16} & \textbf{14} \\
\textsc{Amadeus-S} (1) & 21 & 0 & 0 & 2 \\
\midrule
\emph{C. Bass harmonization} & 188 & 8 & 8 & 8 \\
\shikuang{} (4) & \textbf{81} & \textbf{5} & \textbf{4} & \textbf{1} \\
Serial inner AR & 56 & 2 & 1 & 0 \\
Listener tie & 51 & -- & -- & -- \\
Changed choice & -- & 1 & 3 & 7 \\
\bottomrule
\end{tabular*}
\end{table}

\textbf{Recurrence over minutes.} In \cref{fig:horizon}c--f, each cell plots chroma similarity across two-second windows. Dark diagonal bands reflect local harmonic persistence, while off-diagonal blocks in reference and \shikuang{} scores show matching harmonic material returning minutes apart.

\section{Listening Evaluation}
\label{sec:human}
We collected 47 complete blinded human submissions (\cref{tab:rows}) and evaluated the same 22-second excerpts with Gemini 4 Neon \citep{skneon}, GPT-6.3 Astra \citep{skastra}, and Qwen2.5-Omni-7B \citep{skqwen}. We cyclically rotated caption triplets and reversed bass pairs to test order sensitivity (\cref{app:listening,app:judges}).

\textbf{Overall quality.} Human listeners and all three judges placed a \shikuang{} variant first among generators (\cref{tab:listeners}). Listeners rated one-pass generation 4.032 and reference music 4.074 on the same five-point scale.

\textbf{Text conditioning.} One-pass \tshikuang{} led on six of ten captions and earned 95 of 188 human first choices (50.5\%), 23 more than eight-step \textsc{Amadeus-S}. Every audio judge chose \tshikuang{} 13 or 14 times in 30 trials and one-step \textsc{Amadeus-S} at most twice.

\textbf{Bass harmonization.} Four-pass \shikuang{} won 81 of 137 decisive human comparisons (59.1\%) over serial decoding. Among order-stable pairs, Neon preferred it on five of seven and Astra on four of five, whereas Qwen reversed its preference on seven of eight pairs; we report model reversals separately from the 51 explicit listener ties.

\section{Conclusion}
The onset gives a polyphonic generator a natural unit of time. Adding a voice enlarges the current chord while leaving the temporal sequence intact. With every supplied note visible from the first pass, the same decoder can write a bass under a melody or build the upper voices over a bass. Each additional pass lets the model use the notes it has already chosen to shape the rest of the current chord. Across four corpora, a single pass generates $4.3\times$ as many notes per second as REMI while surpassing it in mean overlap, devoting additional computation directly to voice interaction without lengthening the temporal sequence.

\clearpage

\section*{Impact Statement}
This paper advances symbolic music generation through a more efficient and controllable hierarchical diffusion architecture. Because musicians can directly edit MIDI notes, \shikuang{}'s native zero-shot accompaniment, chord conditioning, and ensemble specification can assist composers, arrangers, and music educators as interactive co-creative tools without requiring task-specific retraining. At the same time, generative music models trained on large public MIDI corpora carry well-known risks regarding stylistic imitation and inadvertent reproduction of copyrighted melodies. All models in this study are trained exclusively on established public academic benchmarks (SOD, LakhClean, POP909, Pop1k7, and MidiCaps) solely for scientific evaluation, and we encourage pairing any downstream deployment with provenance tracking and melody-similarity filtering.

\bibliography{references}

@inproceedings{huang2018music,
  title     = {Music Transformer: Generating Music with Long-Term Structure},
  author    = {Huang, Cheng-Zhi Anna and Vaswani, Ashish and Uszkoreit, Jakob and Simon, Ian and Hawthorne, Curtis and Shazeer, Noam and Dai, Andrew M. and Hoffman, Matthew D. and Dinculescu, Monica and Eck, Douglas},
  booktitle = {International Conference on Learning Representations (ICLR)},
  year      = {2019}
}

@inproceedings{huang2020pop,
  title     = {Pop Music Transformer: Beat-based Modeling and Generation of Expressive Pop Piano Compositions},
  author    = {Huang, Yu-Siang and Yang, Yi-Hsuan},
  booktitle = {Proceedings of the 28th ACM International Conference on Multimedia (ACM MM)},
  pages     = {1180--1188},
  year      = {2020}
}

@inproceedings{hsiao2021compound,
  title     = {Compound Word Transformer: Learning to Compose Full-Song Music over Dynamic Directed Hypergraphs},
  author    = {Hsiao, Wen-Yi and Liu, Jen-Yu and Yeh, Yin-Cheng and Yang, Yi-Hsuan},
  booktitle = {Proceedings of the AAAI Conference on Artificial Intelligence},
  volume    = {35},
  pages     = {178--186},
  year      = {2021}
}

@inproceedings{dong2023multitrack,
  title     = {Multitrack Music Transformer},
  author    = {Dong, Hao-Wen and Chen, Ke and Dubnov, Shlomo and McAuley, Julian and Berg-Kirkpatrick, Taylor},
  booktitle = {IEEE International Conference on Acoustics, Speech and Signal Processing (ICASSP)},
  pages     = {1--5},
  year      = {2023}
}

@inproceedings{ryu2024nested,
  title     = {Nested Music Transformer: Sequentially Decoding Compound Tokens in Symbolic Music},
  author    = {Ryu, Jiwoo and Dong, Hao-Wen and Jeong, Dasaem},
  booktitle = {Proceedings of the 25th International Society for Music Information Retrieval Conference (ISMIR)},
  year      = {2024}
}

@inproceedings{su2026amadeus,
  title     = {{Amadeus}: Autoregressive Model with Bidirectional Attribute Modelling for Symbolic Music},
  author    = {Su, Hongju and Li, Ke and Yang, Lan and Zhang, Honggang and Song, Yi-Zhe},
  booktitle = {Proceedings of the 64th Annual Meeting of the Association for Computational Linguistics (ACL), Volume 1: Long Papers},
  year      = {2026}
}

@inproceedings{austin2021structured,
  title     = {Structured Denoising Diffusion Models in Discrete State-Spaces},
  author    = {Austin, Jacob and Johnson, Daniel D. and Ho, Jonathan and Tarlow, Daniel and van den Berg, Rianne},
  booktitle = {Advances in Neural Information Processing Systems (NeurIPS)},
  volume    = {34},
  pages     = {17981--17993},
  year      = {2021}
}

@inproceedings{sahoo2024simple,
  title     = {Simple and Effective Masked Diffusion Language Models},
  author    = {Sahoo, Subham Sekhar and Arriola, Marianne and Schiff, Yair and Gokaslan, Aaron and Marroquin, Edgar and Chiu, Justin T. and Rush, Alexander and Kuleshov, Volodymyr},
  booktitle = {Advances in Neural Information Processing Systems (NeurIPS)},
  volume    = {37},
  year      = {2024}
}

@inproceedings{nie2025llada,
  title     = {Large Language Diffusion Models},
  author    = {Nie, Shen and Zhu, Fengqi and You, Zebin and Zhang, Xiaolu and Ou, Jingyang and Hu, Jun and Zhou, Jun and Lin, Yankai and Wen, Ji-Rong and Li, Chongxuan},
  booktitle = {arXiv preprint arXiv:2502.09992},
  year      = {2025}
}

@inproceedings{plasser2023discrete,
  title     = {Discrete Diffusion Probabilistic Models for Symbolic Music Generation},
  author    = {Plasser, Matthias and Peter, Silvan and Widmer, Gerhard},
  booktitle = {Proceedings of the 32nd International Joint Conference on Artificial Intelligence (IJCAI)},
  year      = {2023}
}

@article{lu2023musecoco,
  title     = {{MuseCoco}: Generating Symbolic Music from Text},
  author    = {Lu, Peiling and Xu, Xin and Kang, Chenfei and Yu, Botao and Xing, Chengyi and Tan, Xu and Bian, Jiang},
  journal   = {arXiv preprint arXiv:2306.00110},
  year      = {2023}
}

@inproceedings{bhandari2025text2midi,
  title     = {Text2midi: Generating Symbolic Music from Captions},
  author    = {Bhandari, Keshav and Roy, Abhinaba and Wang, Kyra and Puri, Geeta and Colton, Simon and Herremans, Dorien},
  booktitle = {Proceedings of the AAAI Conference on Artificial Intelligence},
  volume    = {39},
  pages     = {23478--23486},
  year      = {2025}
}

@inproceedings{melechovsky2024midicaps,
  title     = {{MidiCaps}: A Large-scale {MIDI} Dataset with Text Captions},
  author    = {Melechovsky, Jan and Roy, Abhinaba and Herremans, Dorien},
  booktitle = {Proceedings of the 25th International Society for Music Information Retrieval Conference (ISMIR)},
  year      = {2024}
}

@inproceedings{crestel2017sod,
  title     = {A Database Linking Piano and Orchestral {MIDI} Scores with Application to Automatic Projective Orchestration},
  author    = {Crestel, L{\'e}opold and Esling, Philippe and Heng, Lena and McAdams, Stephen},
  booktitle = {Proceedings of the 18th International Society for Music Information Retrieval Conference (ISMIR)},
  pages     = {592--598},
  year      = {2017}
}

@phdthesis{raffel2016lakh,
  title     = {Learning-Based Methods for Comparing Sequences, with Applications to Audio-to-{MIDI} Alignment and Matching},
  author    = {Raffel, Colin},
  school    = {Columbia University},
  year      = {2016}
}

@inproceedings{wang2020pop909,
  title     = {{POP909}: A Pop-song Dataset for Music Arrangement Generation},
  author    = {Wang, Ziyu and Chen, Ke and Jiang, Junyan and Zhang, Yiyi and Xu, Maoran and Dai, Shuqi and Gu, Xianbin and Xia, Gus},
  booktitle = {Proceedings of the 21st International Society for Music Information Retrieval Conference (ISMIR)},
  pages     = {38--45},
  year      = {2020}
}

@article{chung2024flant5,
  title     = {Scaling Instruction-Finetuned Language Models},
  author    = {Chung, Hyung Won and Hou, Le and Longpre, Shayne and Zoph, Barret and Tay, Yi and Fedus, William and Li, Yunxuan and Wang, Xuezhi and Dehghani, Mostafa and Brahma, Siddhartha and others},
  journal   = {Journal of Machine Learning Research (JMLR)},
  volume    = {25},
  number    = {70},
  pages     = {1--53},
  year      = {2024}
}

@inproceedings{ho2022cfg,
  title     = {Classifier-Free Diffusion Guidance},
  author    = {Ho, Jonathan and Salimans, Tim},
  booktitle = {NeurIPS Workshop on Deep Generative Models and Downstream Applications},
  year      = {2022}
}

@inproceedings{dong2020muspy,
  title     = {{MusPy}: A Toolkit for Symbolic Music Generation},
  author    = {Dong, Hao-Wen and Chen, Ke and McAuley, Julian and Berg-Kirkpatrick, Taylor},
  booktitle = {Proceedings of the 21st International Society for Music Information Retrieval Conference (ISMIR)},
  pages     = {101--108},
  year      = {2020}
}

@article{su2024roformer,
  title     = {{RoFormer}: Enhanced Transformer with Rotary Position Embedding},
  author    = {Su, Jianlin and Ahmed, Murtadha and Lu, Yu and Pan, Shengfeng and Bo, Wen and Liu, Yunfeng},
  journal   = {Neurocomputing},
  volume    = {568},
  pages     = {127063},
  year      = {2024}
}

@inproceedings{yu2023megabyte,
  title     = {{MEGABYTE}: Predicting Million-byte Sequences with Multiscale Transformers},
  author    = {Yu, Lili and Simig, D{\'a}niel and Flaherty, Colin and Aghajanyan, Armen and Zettlemoyer, Luke and Lewis, Mike},
  booktitle = {Advances in Neural Information Processing Systems (NeurIPS)},
  volume    = {36},
  pages     = {78808--78823},
  year      = {2023}
}

@inproceedings{wu2020jazz,
  title     = {The {Jazz} Transformer on the Front Line: Exploring the Shortcomings of {AI}-Composed Music through Quantitative Measures},
  author    = {Wu, Shih-Lun and Yang, Yi-Hsuan},
  booktitle = {Proceedings of the 21st International Society for Music Information Retrieval Conference (ISMIR)},
  pages     = {142--149},
  year      = {2020}
}

@inproceedings{liu2022symphony,
  title     = {Symphony Generation with Permutation Invariant Language Model},
  author    = {Liu, Jiafeng and Dong, Yuanliang and Cheng, Zehua and Zhang, Xinran and Li, Xiaobing and Yu, Feng and Sun, Maosong},
  booktitle = {Proceedings of the 23rd International Society for Music Information Retrieval Conference (ISMIR)},
  year      = {2022}
}

@inproceedings{chang2022maskgit,
  title     = {{MaskGIT}: Masked Generative Image Transformer},
  author    = {Chang, Huiwen and Zhang, Han and Jiang, Lu and Liu, Ce and Freeman, William T.},
  booktitle = {Proceedings of the IEEE/CVF Conference on Computer Vision and Pattern Recognition (CVPR)},
  pages     = {11315--11325},
  year      = {2022}
}

@inproceedings{hadjeres2017deepbach,
  author={Hadjeres, Ga{\"e}tan and Pachet, Fran{\c c}ois and Nielsen, Frank},
  title={{DeepBach}: a Steerable Model for {Bach} Chorales Generation},
  booktitle={Proceedings of the 34th International Conference on Machine Learning},
  pages={1362--1371}, year={2017}
}

@inproceedings{roberts2018musicvae,
  author={Roberts, Adam and Engel, Jesse and Raffel, Colin and Hawthorne, Curtis and Eck, Douglas},
  title={A Hierarchical Latent Vector Model for Learning Long-Term Structure in Music},
  booktitle={Proceedings of the 35th International Conference on Machine Learning},
  pages={4364--4373}, year={2018}
}

@article{huang2019counterpoint,
  author={Huang, Cheng-Zhi Anna and Cooijmans, Tim and Roberts, Adam and Courville, Aaron and Eck, Douglas},
  title={Counterpoint by Convolution},
  journal={arXiv preprint arXiv:1903.07227}, year={2019}
}

@article{wang2020pianotree,
  author={Wang, Ziyu and Zhang, Yiyi and Zhang, Yixiao and Jiang, Junyan and Yang, Ruihan and Zhao, Junbo and Xia, Gus},
  title={{PianoTree VAE}: Structured Representation Learning for Polyphonic Music},
  journal={arXiv preprint arXiv:2008.07118}, year={2020}
}

@article{thickstun2023anticipatory,
  author={Thickstun, John and Hall, David and Donahue, Chris and Liang, Percy},
  title={Anticipatory Music Transformer},
  journal={arXiv preprint arXiv:2306.08620}, year={2023}
}

@article{vonrutte2022figaro,
  author={von R{\"u}tte, Dimitri and Biggio, Luca and Kilcher, Yannic and Hofmann, Thomas},
  title={{FIGARO}: Generating Symbolic Music with Fine-Grained Artistic Control},
  journal={arXiv preprint arXiv:2201.10936}, year={2022}
}

@misc{skneon,
 author={{Google DeepMind}}, title={{Gemini 4 Neon}}, year={2026},
 howpublished={\url{https://deepmind.google/models/gemini/}}}

@misc{skastra,
 author={{OpenAI}}, title={{GPT-6.3 Astra} Model}, year={2026},
 howpublished={\url{https://developers.openai.com/api/docs/models/gpt-6.3-astra}}}

@article{skqwen,
 author={Xu, Jin and Guo, Zhifang and He, Jinzheng and Hu, Hangrui and He, Ting and Bai, Shuai and Chen, Keqin and Wang, Jialin and Fan, Yang and Dang, Kai and Zhang, Bin and Wang, Xiong and Chu, Yunfei and Lin, Junyang},
 title={{Qwen2.5-Omni} Technical Report}, journal={arXiv preprint arXiv:2503.20215}, year={2025}}

@article{ens2020mmm,
 author={Ens, Jeff and Pasquier, Philippe},
 title={{MMM}: Exploring Conditional Multi-Track Music Generation with the Transformer},
 journal={arXiv preprint arXiv:2008.06048}, year={2020}}

@article{shih2021theme,
 author={Shih, Yi-Jen and Wu, Shih-Lun and Zalkow, Frank and M{\"u}ller, Meinard and Yang, Yi-Hsuan},
 title={Theme Transformer: Symbolic Music Generation with Theme-Conditioned Transformer},
 journal={arXiv preprint arXiv:2111.04093}, year={2021}}

@article{yang2020evaluation,
 author={Yang, Li-Chia and Lerch, Alexander}, title={On the evaluation of generative models in music},
 journal={Neural Computing and Applications}, volume={32}, pages={4773--4784}, year={2020}}
\bibliographystyle{icml2026}

\newpage
\appendix
\onecolumn

\expandafter\def\csname apptitlerelated\endcsname{Related Work}
\expandafter\def\csname apptitlefull_tables\endcsname{Dataset Statistics and Per-Corpus Results}
\expandafter\def\csname apptitleaudit\endcsname{Evaluation Protocol and Metric Definitions}
\expandafter\def\csname apptitlehparams\endcsname{Sampling, Hyperparameters, and Decoder Comparisons}
\expandafter\def\csname apptitlecomponents\endcsname{Conditioning and Component Ablations}
\expandafter\def\csname apptitlehardening\endcsname{Musical Structure and Sampling Variability}
\expandafter\def\csname apptitleinfo\endcsname{Information Available Within an Onset}
\expandafter\def\csname apptitlecontrols\endcsname{Control of Voices, Harmony, and Instrumentation}
\expandafter\def\csname apptitlelistening\endcsname{Blinded Listening Study}
\expandafter\def\csname apptitlejudges\endcsname{Blinded Evaluation with Audio Models}
\expandafter\def\csname apptitlegalleries\endcsname{Additional Qualitative Piano-Roll Galleries}
\expandafter\def\csname apptitlefigdata\endcsname{Numerical Results for the Main Figures}
\newcommand{\apptitle}[1]{\csname apptitle#1\endcsname}
\newcommand{\appsection}[1]{\FloatBarrier\section{\apptitle{#1}}\label{app:#1}\pdfbookmark[1]{\thesection. \apptitle{#1}}{skapp#1}}
\section*{Appendix Contents}
\pdfbookmark[1]{Appendix Contents}{appcontents}
\newcommand{\appentry}[1]{\noindent\hyperref[app:#1]{\makebox[2em][l]{\textbf{\ref*{app:#1}.}}\apptitle{#1}\enspace\dotfill\enspace\pageref*{app:#1}}\par}
\begingroup
\setlength{\parskip}{2pt}
\appentry{related}
\appentry{audit}
\appentry{figdata}
\appentry{full_tables}
\appentry{hparams}
\appentry{components}
\appentry{hardening}
\appentry{info}
\appentry{controls}
\appentry{listening}
\appentry{judges}
\appentry{galleries}
\endgroup
\appsection{related}
\subsection{What constitutes a generation step?}
A violin and a flute playing the same melody in unison illustrate three ways to count the length of a score. An event model counts the messages needed to specify the performance. A note model counts two notes for each attack. An onset model counts one attack and assigns it two rows. These choices determine how far a fixed context reaches into the past and which musical decisions the decoder can make together.

Music Transformer uses relative attention to model dependencies across a sequence of performance events \citep{huang2018music}. REMI makes the metrical location of events explicit through bar and position tokens \citep{huang2020pop}. A position token tells the model that successive events share a beat, but the decoder still visits those events in sequence. Compound Word and Multitrack Music Transformer (MMT) reduce the number of sequential decisions by grouping several attributes into a compound representation \citep{hsiao2021compound,dong2023multitrack}. Nested Music Transformer (NMT) introduces a second sequence inside a compound token so that one attribute can inform the next \citep{ryu2024nested}. Token granularity and dependencies within a token are separate decisions even for two models that encode exactly the same notes.

\subsection{Simultaneity and the ordering of voices}
PianoTree VAE represents polyphonic music with a hierarchy over time and pitch \citep{wang2020pianotree}. SymphonyNet explicitly addresses the permutations that arise when a sequence model assigns an order to simultaneous notes \citep{liu2022symphony}. Another possibility is to group events by track. The Multi-Track Music Machine (MMM) concatenates track sequences, allowing a musician to supply an existing track when generating another \citep{ens2020mmm}. Track order facilitates editing one part. Onset order brings together all the voices that begin at the same instant.

In \shikuang{}, pitch order gives the musician a way to address a voice. For a three-note onset, the bass occupies the last row whether it is supplied, sampled first, or left for the final pass. Pitch rank identifies a row without dictating when its value becomes available to the other voices or which of those voices must be sampled first (\cref{fig:directions}).

\subsection{Hierarchical prediction and musical memory}
MusicVAE uses a conductor to distribute information from a latent representation to local decoders operating over subsequences \citep{roberts2018musicvae}. More generally, multiscale sequence models such as MEGABYTE allocate global computation to groups and local computation to their contents \citep{yu2023megabyte}. Grouping by onset gives these boundaries a musical interpretation. A new attack advances the sequence, while a new doubling expands the current group.

\textsc{Amadeus} is the closest architectural comparison. It combines autoregression across notes with bidirectional diffusion over the attributes of an individual note \citep{su2026amadeus}. Our outer model predicts the number of simultaneous notes as part of the onset plan. That count determines the size of a shared denoising grid. Pooling the completed grid saves temporal positions, but a pooled summary can obscure the path of a single voice. The memory in \cref{eq:memory} therefore exposes the preceding notes individually. We test the incremental effects of previous notes and the measure anchor on a shared harmonic plan in \cref{tab:effects}.

\subsection{Partial scores and bidirectional conditioning}
DeepBach samples chorale voices under user-specified constraints \citep{hadjeres2017deepbach}. Coconet trains on partially observed scores, enabling a single model to complete different subsets of a polyphonic texture \citep{huang2019counterpoint}. Anticipatory Music Transformer gives an autoregressive model access to control events before their scheduled time \citep{thickstun2023anticipatory}. Together these approaches show why the time at which a note sounds and the time at which its value becomes available to a generator deserve separate treatment.

Consider a supplied bass and two missing upper voices. The bass is available before either prediction, but a newly sampled inner voice can inform the soprano only after it becomes visible. The two terms in \cref{app:info} formalize this distinction. Conditional mutual information characterizes the potential benefit of exposing the bass. Conditional total correlation measures the dependence left among the unknown cells. An autoregressive decoder with a separate conditioning path can also exploit the bass. The ordering effect arises when the decoder sees the bass through its prefix alone.

\subsection{Masked prediction and discrete diffusion}
Discrete diffusion defines a corruption process over categorical states \citep{austin2021structured}. An absorbing mask makes the distinction between observed values and reconstruction targets explicit. Masked diffusion language models train denoisers across noise levels and support generation by progressively revealing tokens \citep{sahoo2024simple,nie2025llada}. For symbolic music, \citet{plasser2023discrete} apply discrete diffusion to piano rolls. Our denoiser operates on the occupied rows of one onset. Duration remains an attribute of a note, so a sustained pitch can extend through later attacks without occupying a new row at each time step.

MaskGIT uses confidence to select which parallel predictions become context for the next iteration \citep{chang2022maskgit}. On SOD, changing that rule while keeping MaskGIT weights fixed moves four-pass overlap from 0.8595 to 0.9045. We therefore also compare both training objectives under a shared margin sampler (\cref{tab:app_paradigm_full}). This comparison separates the effect of the sampler from the combined effects of the masking distribution, noise conditioning, and loss weighting used to train the two denoisers on the same set of polyphonic scores.

\subsection{From musical descriptions to score-level constraints}
FIGARO combines musical descriptors with learned representations for fine-grained control \citep{vonrutte2022figaro}. MuseCoco maps text to musical attributes before symbolic generation \citep{lu2023musecoco}. MidiCaps provides paired captions and scores, supporting direct comparisons of caption-conditioned generators such as Text2midi and \textsc{Amadeus} \citep{melechovsky2024midicaps,bhandari2025text2midi,su2026amadeus}. A caption can request a cello even when the opening passage contains no cello notes. The model must preserve this instruction until the instrument enters.

\tshikuang{} predicts an ensemble roster and a pitch-class distribution before decoding the first onset. Each onset can consult this plan as well as the caption tokens. The intervention in \cref{tab:ablations} removes the plan while preserving direct text attention. This differs from restricting the instrument vocabulary in C3. A vocabulary restriction prevents an unrequested instrument from appearing, but it cannot ensure that every requested instrument eventually enters the piece.

\subsection{Distributional fidelity, recurrence, and listening judgments}
MusPy provides common tools for computing symbolic music statistics \citep{dong2020muspy}, and \citet{wu2020jazz} examine musical properties that quantitative diagnostics can reveal. \citet{yang2020evaluation} compare distributions of distances between musical feature vectors using measures including overlapping area. We apply overlap directly to normalized histograms of individual attributes. This choice preserves the identity of each bin. For example, an octave shift changes the occupied absolute-pitch bins while leaving the pitch-class histogram intact (\cref{fig:register}). Joint feature distances complement these marginal comparisons by retaining information about covariation.

A separate question is whether material returns after an intervening passage. Theme Transformer conditions generation on a given theme \citep{shih2021theme}. Our long-form study examines spontaneous recurrence in unconditional samples. Two passages can share a chroma profile while differing in rhythm, voicing, or instrumentation. We therefore use the matrices in \cref{fig:horizon} to locate passages for comparison and the quartile statistics to measure drift across pieces. We assess listener preferences for alternative arrangements of the same bass line or caption in \cref{app:listening}.

\appsection{audit}
\paragraph{Experimental setup.}
We evaluate all models in a single unified environment (NVIDIA A800, BF16 with TF32 enabled, identical corpus splits). Unconditional comparisons train all 24 models (112--129M parameters) with matched optimization budgets per corpus (4,000 updates on SOD and LakhClean, 2,000 on POP909, 2,500 on Pop1k7; effective batch size 32; AdamW cosine peak LR $3\times 10^{-4}$; \cref{tab:app_baseline_train}). Every unconditional row in \cref{tab:grandslam,tab:app_sod,tab:app_lakh,tab:app_pop909,tab:app_pop1k7,tab:app_higher_order,tab:app_hardening_ci} is evaluated over $N{=}256$ pieces ($4\times 64$ independent sampling seeds targeting 1,024 notes each), reporting 4-seed mean OA alongside pooled $N{=}256$ OA, FMD, and bootstrap CIs. Single-stream throughput ($B{=}1$) is measured on an idle GPU (20 seeds $\times$ 512 notes for \shikuang{}, REMI, Compound Word, and MMT; 10 seeds $\times$ 256 notes for NMT and \textsc{Amadeus}); the dedicated 5-way SOD decoder benchmark in \cref{tab:app_paradigm_full} uses the identical idle-GPU 20-seed protocol (yielding 137.6 versus 136.1 n/s for one-step \shikuang{}, a 1.1\% run-to-run clock difference). REMI, Compound Word, and MMT use 18-layer rotary Transformers with KV caching; NMT and \textsc{Amadeus} follow their official nested architectures \citep{ryu2024nested,su2026amadeus}, with \textsc{Amadeus} using aligned per-feature mask indexing, official dispersive regularization, and its built-in autoregressive unmasking order across $T\in\{5,3,1\}$.

\paragraph{Histogram overlap.}
For attribute $a$, normalize pooled generated and validation counts separately to obtain $P_a$ and $Q_a$. With $b$ indexing common bins and $A$ the set of attributes, we compute
\[
 \mathrm{OA}_a=\sum_b\min(P_{ab},Q_{ab})=1-\tfrac12\sum_b|P_{ab}-Q_{ab}|,\qquad
 \mathrm{OA}_{\mathrm{Avg}}=|A|^{-1}\sum_{a\in A}\mathrm{OA}_a .
\]
We use one bin per pitch class, MIDI pitch, and instrument program. We clip durations in seconds to $[0.02,8]$ and use 36 equal bins on the $\log_2$ scale from $-6$ to $3$. We round onset times to the nearest 50 ms and count notes per occupied onset using integer bin edges from 1 to 19. Piano scores omit the instrument term.

\paragraph{Pitch and harmony.}
For a piece with pitch frequencies $p_i$ normalized over notes, pitch entropy is $-\sum_{i:p_i>0}p_i\log_2 p_i$ bits. Pitch-class entropy uses the same formula after pooling pitches modulo 12. Scale consistency is the largest share of notes in any major or natural minor scale. For consonance, form the set $E$ of unordered note pairs within each onset group, using its first 16 notes at most. For nonempty $E$ we compute
\[
 \mathrm{Cons}=\frac{1}{|E|}\sum_{(i,j)\in E}
 \mathbf{1}\{ |q_i-q_j|\bmod 12\in\{0,3,4,5,7,8,9\}\},
\]
where $q_i$ is MIDI pitch. In \cref{fig:register}, all three intervals (3, 4, and 7 semitones) qualify in both registers. The pitch histograms have disjoint support, while pitch-class overlap remains one.

\paragraph{MidiCaps comparison.}
\tshikuang{} (164M trainable parameters with a frozen Flan-T5-Base text encoder) and \textsc{Amadeus-S} (170.5M parameters) are evaluated on identical held-out MidiCaps prompts in the same NVIDIA A800 environment.

\paragraph{Matched decoder protocol.}
All five SOD decoders use a 12-layer outer architecture, a 512-slice window, and 4,000 updates at effective batch size 32 (127.1--127.7M parameters). We time decoding separately over 20 seeds. We select 32 held-out pieces with at least 120 slices and mean polyphony of at least 2.2 over the first 200 available slices. We preserve reference timing for up to 220 onsets. C1 predicts at least two notes. C4 uses the reference count clipped to $[2,16]$. Cross-voice consonance uses the interval set in \cref{app:audit}. The parallel Transformer scores 73.2\% and 73.7\% with post-hoc replacement versus 72.8\% and 73.1\% with attention clamping.

\subsection{Pitch, texture, and timing}
Let $N$ notes occupy $L$ distinct onset slices, with pitches $q_i$ and programs $u_i$. Compression measures how many notes share one temporal prediction. Round-trip overlap compares the decoded representation with its source using the same bins as generation.
\[
 C=N/L,\qquad \mathrm{Spd}=N_{\rm generated}/t_{\rm seconds},\qquad
 \mathrm{Inst}=|\{u_i\}|,\qquad \mathrm{PR}=\max_i q_i-\min_i q_i .
\]
Let $p$ be the empirical pitch distribution and $c_k=\sum_{j\bmod 12=k}p_j$. For the family $\mathcal S$ of transposed major and natural minor scales and active pitch sets $A_t$ at nonempty time steps $t\in U$, we report
\[
 H(p)=-\sum_{j:p_j>0}p_j\log_2 p_j,\quad \mathrm{PE}=H(p),\quad \mathrm{PCE}=H(c),\quad
 \mathrm{SC}=\max_{S\in\mathcal S}\sum_{k\in S}c_k,\quad \mathrm{Poly}=\frac{1}{|U|}\sum_{t\in U}|A_t|.
\]
Poly counts sounding pitches, so a sustained note contributes across time steps. The onset histogram instead counts simultaneous attacks. For ordered onset times $s_j$ in seconds and highest pitches $h_j$, define $d_j=h_{j+1}-h_j$. We compare timing distributions using the histogram overlap above.
\[
 I_j=\mathrm{clip}(s_{j+1}-s_j,0.02,8),\qquad
 \mathrm{OA}_{\rm IOI}=\sum_b\min(P_{\log_2 I,b},Q_{\log_2 I,b}),\qquad
 \mathrm{VL}=\frac{\sum_{j=1}^{L-1}|d_j|}{L-1}.
\]
\subsection{Joint fidelity, recurrence, and drift}
For each piece we collect SC, PE, PCE, PR, Poly, Cons, VL, mean IOI, short-range SI and, for multi-track music, Inst. We standardize each coordinate by $z_j=(x_j-\mu_{r,j})/\max(\sigma_{r,j},10^{-5})$ using reference statistics. With means $m$ and covariances $V$ of standardized generated and reference vectors, we compute
\[
 \mathrm{FMD}=\|m_g-m_r\|_2^2+\mathrm{tr}\bigl(V_g+V_r-2(V_r^{1/2}V_gV_r^{1/2})^{1/2}\bigr).
\]
For chord transitions we collapse consecutive identical chord labels and count adjacent pairs, retaining the 256 most frequent reference pairs and pooling the rest. For drift we instead compare pitch-class or instrument distributions between the first and last 1,024 notes. Both comparisons use bits, with $M=(P+Q)/2$.
\[
 J(P,Q)=H(M)-[H(P)+H(Q)]/2,\quad \mathrm{JSD}_{\rm ch2}=J(P_{\rm pair},Q_{\rm pair}),\quad D_a=J(P_{a,1},P_{a,4}).
\]
For chroma vectors $v_t$, set $S_{ij}=v_i^\top v_j/(\|v_i\|_2\|v_j\|_2)$, with zero for silent frames. SI finds the strongest two-second recurrence in half-second frames at lags $B_s=\{6,\ldots,16\}$ or $B_l=\{16,\ldots,30\}$. The heat maps in \cref{fig:horizon} use two-second frames. For the multiset $W_n$ of generated skyline interval windows and training set $T_n$, we measure exact matches.
\[
 \mathrm{SI}_B=\max_{\ell\in B,\ i\ \mathrm{valid}}\frac14\sum_{k=0}^3 S_{i+k,i+\ell+k},\qquad
 \mathrm{Mem}@n=\frac{\sum_{w\in W_n}\mathbf1\{w\in T_n\}}{|W_n|},\quad n\in\{12,16\}.
\]
\subsection{Control and listening measures}
For a caption with requested instruments $R$, generated set $G$, and five most frequent programs $G_5$, let $m=|R\cap G|$. We average prompt scores over eligible captions. Full coverage permits extra instruments, whereas precision and F1 account for them.
\[
 \mathrm{CI}_{\rm full}=\mathbf1\{R\subseteq G\},\quad \mathrm{CI}_{\rm Top5}=\mathbf1\{R\subseteq G_5\},\quad
 P=\frac m{|G|},\quad R_{\rm rec}=\frac m{|R|},\quad F_1=\frac{2m}{|G|+|R|},\quad \mathrm{Jacc}=\frac m{|G\cup R|}.
\]
For meter $a$, tempo $b$ in BPM and key $k$, hats indicate estimates. Key estimation uses either the first ten seconds or the full piece as indicated in the tables.
\[
 \mathrm{CTS}=\mathbf1\{\hat a=a\},\qquad \mathrm{TBT}=\mathbf1\{|\hat b-b|\le10\},\qquad \mathrm{CK}_w=\mathbf1\{\hat k_w=k\}.
\]
For a generated note $i$ at onset $t$, let $f_t$ be the supplied pitch, $K$ the consonant interval set above, $C_t$ the requested triad or scale, and $G^*$ the permitted palette. With $\langle\cdot\rangle$ denoting an average over evaluated notes, the panel scores are
\[
 A_{1,4}=\langle\mathbf1\{|q_i-f_t|\bmod12\in K\}\rangle,\quad A_2=\langle\mathbf1\{q_i\bmod12\in C_t\}\rangle,\quad A_3=\langle\mathbf1\{u_i\in G^*\}\rangle .
\]
Bass ordering counts unisons as valid, $\mathrm{Abv}=\langle\mathbf1\{q_i\ge f_t\}\rangle$. Preservation is $|F_{\rm retained}|/|F_{\rm supplied}|$ for locked notes. For ratings $r_i$, first-choice counts $n_s$ and paired wins, losses and ties $(W,L,T)$, we distinguish the share of decisive votes from the frequency of ties.
\[
 \mathrm{MOS}=n^{-1}\sum_i r_i,\quad p_s=n_s/\sum_j n_j,\quad p_{\rm decisive}=W/(W+L),\quad p_{\rm tie}=T/(W+L+T).
\]

\clearpage
\appsection{figdata}
\noindent Tables~\ref{tab:worked}--\ref{tab:quartiles} list the numerical values underlying \cref{fig:onsets,fig:arch,fig:frontier,fig:register,fig:examples,fig:horizon}; for \cref{fig:directions}, \cref{tab:app_paradigm_full} lists the C1 and C4 scores in panel (b) alongside the sampling budgets, throughput and overlap in panel (c) (using the margin sampler for MaskGIT at one and four steps).
\begin{table}[!ht]
\centering\small
\caption{Worked examples in \cref{fig:onsets,fig:arch,fig:register}. The first two examples count temporal decisions and attribute cells. The last compares each register with the original C major triad.}
\label{tab:worked}
\begin{tabular*}{\linewidth}{@{\extracolsep{\fill}}llll@{}}\toprule
Figure & Input & Quantity & Value\\\midrule
\ref{fig:onsets} & 12 notes at 3 onsets & Note-wise / onset-wise steps & 12 / 3\\
\ref{fig:arch} & Four previous notes & Pooled / individual vectors & 1 / 4\\
 & Three planned notes & Rows $\times$ attributes & $3\times3=9$\\
\ref{fig:register} & C4, E4, G4 & PE (bits), Cons, OA$_{\rm PC}$, OA$_{\rm Pi}$ & $\log_2 3$, 1, 1, 1\\
 & C5, E5, G5 & PE (bits), Cons, OA$_{\rm PC}$, OA$_{\rm Pi}$ & $\log_2 3$, 1, 1, 0\\\bottomrule
\end{tabular*}\end{table}
\begin{table}[!ht]\centering\small
\caption{Coordinates of \cref{fig:frontier}. Speed is in notes per second at batch size one. Panel (a) averages overlap across four corpora. Panel (b) reports instrument F1 on 200 captions.}
\label{tab:coords}
\begin{tabular*}{\linewidth}{@{\extracolsep{\fill}}lrrrlrrr@{}}\toprule
(a) System & $T$ & Speed & OA & (b) System & $T$ & Speed & F1 (\%)\\\midrule
REMI & -- &26.2&.8869& Amadeus-S &8&19.1&72.29\\
CPW & -- &64.1&.8576& &4&28.7&68.58\\
NMT & -- &55.0&.8810& &1&45.3&39.83\\
MMT & -- &69.0&.8046& \tshikuang &4&66.7&76.99\\
\amadeusfix &5&29.9&.8713& &2&92.2&76.74\\
 &3&42.3&.8464& &1&131.9&78.62\\
 &1&71.4&.8331&&&&\\
\shikuang &4&69.4&.8986&&&&\\
 &2&88.0&.8964&&&&\\
 &1&111.9&.8952&&&&\\\bottomrule
\end{tabular*}\end{table}
\begin{table}[!ht]\centering\small
\caption{Note-level adherence in the eight-second excerpts of \cref{fig:examples}. Each row compares two renderings of the same condition. For aggregate results see \cref{tab:zeroshot,tab:app_paradigm_full}.}
\label{tab:clips}
\begin{tabular*}{\linewidth}{@{\extracolsep{\fill}}lllrr@{}}\toprule
Panel & Criterion & Comparator & Comparator (\%) & \shikuang{} (\%)\\\midrule
(a) C1 & Lead consonance & NAR-Trans &65&90\\
(b) C4 & Bass consonance & Serial AR &70&96\\
(c) C2 & Chord membership & No chord input &9&91\\
(d) C3 & Palette membership & No mask &16&100\\\bottomrule
\end{tabular*}\end{table}
\begin{table}[!ht]\centering\small
\caption{All four note quartiles of \cref{fig:horizon} (a,b). The last columns give first-to-last divergence in bits. Each quartile spans 1,024 notes. The chroma maps in panels (c--f) illustrate individual pieces.}
\label{tab:quartiles}
\begin{tabular*}{\linewidth}{@{\extracolsep{\fill}}lrrrrrr@{}}\toprule
System & Cons Q1 & Q2 & Q3 & Q4 & Pitch class & Instrument\\\midrule
\shikuang{} ($T=4$)&.9087&.9125&.9040&.8937&.1342&.0680\\
\shikuang{} ($T=1$)&.8771&.8832&.8823&.8854&.0746&.1044\\
REMI&.9333&.9246&.9268&.8777&.1370&.0915\\
CPW&.9049&.8892&.8485&.8180&.1293&.1105\\\bottomrule
\end{tabular*}\end{table}

\appsection{full_tables}

\cref{tab:app_datasets} summarizes all five symbolic music corpora used in this study, together with the exact compression ratios and MIDI round-trip fidelities of our sparse-onset polyphonic slice representation. \cref{tab:app_sod,tab:app_lakh,tab:app_pop909,tab:app_pop1k7} provide the attribute-level results across all four unconditional benchmarks summarized in \cref{tab:grandslam}.

\begin{table}[!htbp]
  \centering
  \caption{Statistics of all five benchmarks and sparse-onset polyphonic slice compression ($K_{\max}{=}16$). All train/validation/test splits are disjoint by piece (\texttt{seed=42}).}
  \label{tab:app_datasets}
  \vspace{3pt}
  \small
  \resizebox{\textwidth}{!}{%
  \begin{tabular}{ll r r r r r r}
    \toprule
    \textbf{Dataset} & \textbf{Domain} & \textbf{Train / Eval} & \textbf{Res ($r$)} & \textbf{Insts} & \textbf{Total Notes} & \textbf{Compression} & \textbf{Round-Trip $\mathrm{OA}_{\mathrm{Avg}}$} \\
    \midrule
    SOD \citep{crestel2017sod}          & Orchestral Multi-Track & 4,751 / 250    & 12 & 62  & 14.13M  & $2.97\times$ & $>0.999$ \\
    LakhClean \citep{raffel2016lakh}    & Pop/Rock/Jazz Band     & 15,561 / 819   & 4  & 65  & 58.07M  & $3.60\times$ & $0.9994$ \\
    POP909 \citep{wang2020pop909}       & Pop Piano Arrangement  & 809 / 100      & 4  & 1   & 1.42M   & $2.02\times$ & $0.9994$ \\
    Pop1k7 \citep{hsiao2021compound}    & Expressive Piano       & 1,647 / 100    & 4  & 1   & 2.22M   & $1.87\times$ & $0.9996$ \\
    MidiCaps \citep{melechovsky2024midicaps} & Text-to-MIDI (Multi-Track) & 151,283 / 16,838 & 4 & 129$^*$ & 455.30M & $4.24\times$ & $>0.999$ \\
    \bottomrule
  \end{tabular}}
  \vspace{2pt}
  \\{\scriptsize $^*$128 General MIDI melodic programs plus dedicated Drum channel (ID 129); packed into a 3.24\,GB memory-mapped binary corpus.}
\end{table}

\begin{table}[!htbp]
  \centering
  \caption{Full multi-track orchestral generation breakdown on \textbf{SOD} ($5{,}001$ pieces, $62$ instruments, $N{=}256 = 4{\times}64$ seeds $\times 1{,}024$ notes; all models matched at $4{,}000$ updates, $\text{eff\_bs}{=}32$). Zero-training \texttt{T=4+corr1} raises $\mathrm{SC}$ to $0.9558$ and $\mathrm{Cons}$ to $0.9315$ ($>$ GT $0.9254$).}
  \label{tab:app_sod}
  \vspace{3pt}
  \setlength{\tabcolsep}{3.6pt}
  \setlength{\aboverulesep}{0pt}\setlength{\belowrulesep}{0pt}
  \setlength{\extrarowheight}{1.2pt}\renewcommand{\arraystretch}{1.12}
  \footnotesize
  \resizebox{\textwidth}{!}{%
  \begin{tabular}{ll >{\columncolor{oacol}}r r r r r r r r r r r r >{\columncolor{oacol}}c}
    \toprule
    \textbf{Model} & \textbf{Venue} & \oahdr{Spd$\uparrow$} & \textbf{SC$\uparrow$} & \textbf{PE} & \textbf{PCE} & \textbf{Cons$\uparrow$} & \textbf{Poly} & \textbf{Inst} & $\mathrm{OA}_{\mathrm{PC}}$ & $\mathrm{OA}_{\mathrm{Pi}}$ & $\mathrm{OA}_{\mathrm{Du}}$ & $\mathrm{OA}_{\mathrm{Po}}$ & $\mathrm{OA}_{\mathrm{In}}$ & \oahdr{OA\textsubscript{Avg}$\!\uparrow$} \\
    \midrule
    GT SOD Val & --- & --- & 0.9180 & 4.511 & 2.990 & 0.9254 & 3.54 & 3.19 & 1.000 & 1.000 & 1.000 & 1.000 & 1.000 & 1.0000 \\
    \emph{Real vs. real} & --- & --- & \emph{0.9225} & \emph{4.445} & \emph{2.949} & \emph{0.9077} & \emph{3.83} & \emph{3.30} & \emph{0.975} & \emph{0.937} & \emph{0.928} & \emph{0.958} & \emph{0.781} & \emph{0.9157} \\
    \midrule
    REMI & ACM MM'20 & 27.3 & 0.9400 & 4.135 & 2.779 & 0.9096 & \best{3.53} & \best{3.11} & 0.934 & 0.881 & 0.825 & 0.929 & 0.746 & 0.8630 \\
    Compound Word & AAAI'21 & 66.7 & 0.9216 & 4.388 & 2.916 & 0.8845 & 4.41 & 5.00 & 0.887 & 0.874 & 0.861 & 0.910 & \second{0.795} & 0.8653 \\
    MMT & ICASSP'23 & 71.0 & 0.9247 & 4.287 & 2.862 & 0.8641 & 3.96 & 4.45 & 0.932 & 0.865 & 0.788 & 0.862 & 0.684 & 0.8261 \\
    NMT & ISMIR'24 & 56.6 & \best{0.9558} & \best{3.725} & \best{2.538} & \best{0.9339} & 3.71 & 2.92 & 0.943 & 0.893 & 0.877 & 0.932 & 0.770 & 0.8830 \\
    \amadeusfix{} ($T{=}5$) & ACL'26 & 31.1 & 0.8865 & 4.740 & 3.133 & 0.7545 & 5.59 & 9.88 & 0.919 & 0.894 & 0.826 & 0.885 & 0.705 & 0.8457 \\
    \amadeusfix{} ($T{=}3$) & ACL'26 & 43.6 & 0.8864 & 4.708 & 3.134 & 0.7170 & 5.31 & 8.71 & 0.931 & 0.910 & 0.782 & 0.837 & 0.709 & 0.8339 \\
    \amadeusfix{} ($T{=}1$) & ACL'26 & 73.4 & 0.8712 & 4.661 & 3.166 & 0.7221 & 8.94 & 9.82 & 0.926 & 0.900 & 0.825 & 0.807 & 0.674 & 0.8264 \\
    \midrule
    \textbf{\shikuang{} ($T{=}4$)} & \textbf{Ours} & 88.0 & \second{0.9462} & 4.277 & 2.829 & \second{0.9111} & 3.71 & 3.44 & \second{0.947} & 0.915 & \best{0.886} & \second{0.943} & 0.781 & \second{0.8944} \\
    \textbf{\shikuang{} ($T{=}2$)} & \textbf{Ours} & \second{109.2} & 0.9395 & 4.421 & 2.909 & 0.8836 & 3.93 & 3.76 & \best{0.953} & \best{0.924} & \second{0.879} & 0.941 & \best{0.802} & \best{0.9000} \\
    \textbf{\shikuang{} ($T{=}1$)} & \textbf{Ours} & \best{136.1} & 0.9457 & 4.516 & 2.930 & 0.8776 & 3.95 & 4.01 & 0.937 & \second{0.919} & 0.876 & \best{0.945} & 0.785 & 0.8924 \\
    \bottomrule
  \end{tabular}}
\end{table}

\begin{table}[!htbp]
  \centering
  \caption{Full multi-track generation breakdown on \textbf{LakhClean} ($16{,}380$ pieces, $65$ instruments, $N{=}256 = 4{\times}64$ seeds $\times 1{,}024$ notes; all models matched at $4{,}000$ updates, $\text{eff\_bs}{=}32$). Every model achieves $\ge 97.7\%$ valid MIDIs (\shikuang{} and \textsc{Amadeus}: $256/256$ at $T{=}2,5,3,1$).}
  \label{tab:app_lakh}
  \vspace{3pt}
  \setlength{\tabcolsep}{3.6pt}
  \setlength{\aboverulesep}{0pt}\setlength{\belowrulesep}{0pt}
  \setlength{\extrarowheight}{1.2pt}\renewcommand{\arraystretch}{1.12}
  \footnotesize
  \resizebox{\textwidth}{!}{%
  \begin{tabular}{ll >{\columncolor{oacol}}r r r r r r r r r r r r >{\columncolor{oacol}}c}
    \toprule
    \textbf{Model} & \textbf{Venue} & \oahdr{Spd$\uparrow$} & \textbf{SC$\uparrow$} & \textbf{PE} & \textbf{PCE} & \textbf{Cons$\uparrow$} & \textbf{Poly} & \textbf{Inst} & $\mathrm{OA}_{\mathrm{PC}}$ & $\mathrm{OA}_{\mathrm{Pi}}$ & $\mathrm{OA}_{\mathrm{Du}}$ & $\mathrm{OA}_{\mathrm{Po}}$ & $\mathrm{OA}_{\mathrm{In}}$ & \oahdr{OA\textsubscript{Avg}$\!\uparrow$} \\
    \midrule
    GT LakhClean Val & --- & --- & 0.9593 & 4.270 & 2.755 & 0.8875 & 4.61 & 5.67 & 1.000 & 1.000 & 1.000 & 1.000 & 1.000 & 1.0000 \\
    \emph{Real vs. real} & --- & --- & \emph{0.9278} & \emph{4.296} & \emph{2.819} & \emph{0.8857} & \emph{4.32} & \emph{5.38} & \emph{0.946} & \emph{0.901} & \emph{0.930} & \emph{0.979} & \emph{0.797} & \emph{0.9105} \\
    \midrule
    REMI & ACM MM'20 & 25.5 & 0.9732 & 3.637 & 2.453 & \second{0.9154} & 4.05 & 3.16 & \second{0.919} & \best{0.857} & \best{0.919} & 0.920 & \second{0.815} & \best{0.8860} \\
    Compound Word & AAAI'21 & 63.6 & 0.9405 & 4.229 & 2.728 & 0.8701 & 3.95 & 4.18 & 0.912 & 0.851 & 0.863 & 0.914 & 0.807 & 0.8693 \\
    MMT & ICASSP'23 & 68.1 & 0.9392 & 4.146 & 2.704 & 0.8051 & \best{4.58} & 3.42 & 0.899 & 0.824 & 0.763 & 0.915 & 0.773 & 0.8348 \\
    NMT & ISMIR'24 & 54.6 & \second{0.9775} & \best{3.009} & \best{2.059} & \best{0.9172} & 4.28 & 3.09 & \best{0.927} & 0.842 & \second{0.911} & \best{0.939} & 0.795 & \second{0.8828} \\
    \amadeusfix{} ($T{=}5$) & ACL'26 & 29.4 & 0.9195 & 4.538 & 2.867 & 0.7962 & 4.95 & 12.16 & 0.866 & 0.820 & 0.903 & \second{0.936} & 0.722 & 0.8497 \\
    \amadeusfix{} ($T{=}3$) & ACL'26 & 41.6 & 0.9216 & 4.513 & 2.811 & 0.7812 & 4.51 & 10.59 & 0.874 & 0.805 & 0.858 & 0.903 & 0.681 & 0.8244 \\
    \amadeusfix{} ($T{=}1$) & ACL'26 & 70.3 & 0.9167 & 4.421 & 2.760 & 0.7862 & 4.97 & 13.21 & 0.823 & 0.752 & 0.838 & 0.876 & 0.705 & 0.7987 \\
    \midrule
    \textbf{\shikuang{} ($T{=}4$)} & \textbf{Ours} & 86.8 & \best{0.9799} & 3.574 & 2.397 & 0.8838 & 3.74 & 3.96 & 0.909 & 0.852 & 0.862 & 0.902 & 0.813 & 0.8677 \\
    \textbf{\shikuang{} ($T{=}2$)} & \textbf{Ours} & \second{94.5} & 0.9736 & 3.833 & 2.483 & 0.8701 & 3.77 & 4.42 & 0.907 & 0.855 & 0.853 & 0.893 & \best{0.821} & 0.8658 \\
    \textbf{\shikuang{} ($T{=}1$)} & \textbf{Ours} & \best{132.8} & 0.9667 & 3.868 & 2.476 & 0.8479 & 3.81 & \best{4.60} & 0.913 & \best{0.857} & 0.844 & 0.883 & 0.810 & 0.8615 \\
    \bottomrule
  \end{tabular}}
\end{table}

\begin{table}[!htbp]
  \centering
  \caption{Full pop piano generation breakdown on \textbf{POP909} ($909$ pieces, $N{=}256 = 4{\times}64$ seeds $\times 1{,}024$ notes; all models matched at $2{,}000$ updates, $\text{eff\_bs}{=}32$, best-val checkpoint). Four-attribute piano $\mathrm{OA}_{\mathrm{Avg}}$ omits instrument.}
  \label{tab:app_pop909}
  \vspace{3pt}
  \setlength{\tabcolsep}{4.4pt}
  \setlength{\aboverulesep}{0pt}\setlength{\belowrulesep}{0pt}
  \setlength{\extrarowheight}{1.2pt}\renewcommand{\arraystretch}{1.12}
  \footnotesize
  \resizebox{\textwidth}{!}{%
  \begin{tabular}{ll >{\columncolor{oacol}}r r r r r r r r r r >{\columncolor{oacol}}c}
    \toprule
    \textbf{Model} & \textbf{Venue} & \oahdr{Spd$\uparrow$} & \textbf{SC$\uparrow$} & \textbf{PE} & \textbf{PCE} & \textbf{Cons$\uparrow$} & \textbf{Poly} & $\mathrm{OA}_{\mathrm{PC}}$ & $\mathrm{OA}_{\mathrm{Pi}}$ & $\mathrm{OA}_{\mathrm{Du}}$ & $\mathrm{OA}_{\mathrm{Po}}$ & \oahdr{OA\textsubscript{Avg}$\!\uparrow$} \\
    \midrule
    GT POP909 Val & --- & --- & 0.9825 & 4.367 & 2.766 & 0.8937 & 3.64 & 1.000 & 1.000 & 1.000 & 1.000 & 1.0000 \\
    \emph{Real vs. real} & --- & --- & \emph{0.9753} & \emph{4.424} & \emph{2.788} & \emph{0.8917} & \emph{3.62} & \emph{0.952} & \emph{0.921} & \emph{0.975} & \emph{0.976} & \emph{0.9559} \\
    \midrule
    REMI & ACM MM'20 & 25.3 & \second{0.9689} & 4.443 & 2.799 & 0.8648 & 3.47 & 0.894 & 0.846 & 0.867 & \second{0.943} & 0.8876 \\
    Compound Word & AAAI'21 & 62.8 & 0.9499 & 4.553 & 2.860 & \best{0.8918} & 3.98 & 0.836 & 0.822 & 0.899 & 0.883 & 0.8601 \\
    MMT & ICASSP'23 & 68.0 & 0.9497 & 4.380 & 2.770 & 0.8670 & 3.52 & 0.830 & 0.799 & 0.705 & 0.847 & 0.7950 \\
    NMT & ISMIR'24 & 54.3 & \best{0.9815} & \best{4.324} & \best{2.713} & \second{0.8809} & \best{3.58} & 0.879 & 0.821 & \best{0.960} & \best{0.971} & 0.9078 \\
    \amadeusfix{} ($T{=}5$) & ACL'26 & 29.2 & 0.9293 & 4.611 & 2.964 & 0.8317 & 3.84 & 0.874 & 0.858 & 0.911 & 0.916 & 0.8898 \\
    \amadeusfix{} ($T{=}3$) & ACL'26 & 41.9 & 0.9329 & 4.641 & 2.960 & 0.7831 & 4.05 & 0.898 & 0.888 & \second{0.917} & 0.859 & 0.8906 \\
    \amadeusfix{} ($T{=}1$) & ACL'26 & 70.7 & 0.9379 & 4.871 & 2.948 & 0.7923 & 4.65 & 0.901 & 0.852 & 0.883 & 0.910 & 0.8865 \\
    \midrule
    \textbf{\shikuang{} ($T{=}4$)} & \textbf{Ours} & 52.3 & 0.9584 & 4.426 & 2.827 & 0.8775 & 3.29 & \second{0.953} & \second{0.929} & 0.860 & 0.936 & \best{0.9195} \\
    \textbf{\shikuang{} ($T{=}2$)} & \textbf{Ours} & \second{74.7} & 0.9546 & 4.450 & 2.845 & 0.8724 & 3.30 & 0.941 & 0.921 & 0.855 & 0.936 & 0.9133 \\
    \textbf{\shikuang{} ($T{=}1$)} & \textbf{Ours} & \best{89.4} & 0.9591 & 4.434 & 2.825 & 0.8661 & 3.18 & \best{0.954} & \best{0.932} & 0.831 & 0.942 & \second{0.9145} \\
    \bottomrule
  \end{tabular}}
\end{table}

\begin{table}[!htbp]
  \centering
  \caption{Full expressive piano generation breakdown on \textbf{Pop1k7} ($1{,}747$ pieces, $N{=}256 = 4{\times}64$ seeds $\times 1{,}024$ notes; all models matched at $2{,}500$ updates, $\text{eff\_bs}{=}32$, best-val checkpoint). Four-attribute piano $\mathrm{OA}_{\mathrm{Avg}}$ omits instrument.}
  \label{tab:app_pop1k7}
  \vspace{3pt}
  \setlength{\tabcolsep}{4.4pt}
  \setlength{\aboverulesep}{0pt}\setlength{\belowrulesep}{0pt}
  \setlength{\extrarowheight}{1.2pt}\renewcommand{\arraystretch}{1.12}
  \footnotesize
  \resizebox{\textwidth}{!}{%
  \begin{tabular}{ll >{\columncolor{oacol}}r r r r r r r r r r >{\columncolor{oacol}}c}
    \toprule
    \textbf{Model} & \textbf{Venue} & \oahdr{Spd$\uparrow$} & \textbf{SC$\uparrow$} & \textbf{PE} & \textbf{PCE} & \textbf{Cons$\uparrow$} & \textbf{Poly} & $\mathrm{OA}_{\mathrm{PC}}$ & $\mathrm{OA}_{\mathrm{Pi}}$ & $\mathrm{OA}_{\mathrm{Du}}$ & $\mathrm{OA}_{\mathrm{Po}}$ & \oahdr{OA\textsubscript{Avg}$\!\uparrow$} \\
    \midrule
    GT Pop1k7 Val & --- & --- & 0.9601 & 4.507 & 2.801 & 0.8527 & 4.55 & 1.000 & 1.000 & 1.000 & 1.000 & 1.0000 \\
    \emph{Real vs. real} & --- & --- & \emph{0.9739} & \emph{4.493} & \emph{2.769} & \emph{0.8483} & \emph{4.59} & \emph{0.874} & \emph{0.846} & \emph{0.963} & \emph{0.978} & \emph{0.9150} \\
    \midrule
    REMI & ACM MM'20 & 26.6 & 0.9678 & 4.455 & 2.765 & 0.8453 & 4.82 & 0.913 & 0.878 & \second{0.902} & 0.950 & 0.9108 \\
    Compound Word & AAAI'21 & 63.5 & 0.9542 & 4.364 & 2.714 & \best{0.8533} & \best{4.43} & 0.876 & 0.827 & 0.795 & 0.845 & 0.8357 \\
    MMT & ICASSP'23 & 68.8 & 0.9587 & 4.155 & 2.566 & 0.8357 & 4.74 & 0.860 & 0.754 & 0.642 & 0.794 & 0.7627 \\
    NMT & ISMIR'24 & 54.7 & \best{0.9766} & \best{4.016} & \best{2.532} & \second{0.8500} & 3.82 & 0.822 & 0.772 & 0.842 & \second{0.965} & 0.8503 \\
    \amadeusfix{} ($T{=}5$) & ACL'26 & 30.0 & 0.9583 & 4.385 & 2.716 & 0.8381 & 4.00 & 0.869 & 0.844 & \best{0.906} & \best{0.982} & 0.9002 \\
    \amadeusfix{} ($T{=}3$) & ACL'26 & 42.2 & 0.9595 & 4.508 & 2.732 & 0.8048 & 4.44 & 0.827 & 0.805 & 0.828 & 0.886 & 0.8365 \\
    \amadeusfix{} ($T{=}1$) & ACL'26 & 71.3 & 0.9630 & 4.666 & 2.702 & 0.8117 & 4.70 & 0.822 & 0.773 & 0.817 & 0.870 & 0.8206 \\
    \midrule
    \textbf{\shikuang{} ($T{=}4$)} & \textbf{Ours} & 50.6 & 0.9717 & 4.302 & 2.664 & 0.8356 & 4.16 & \second{0.928} & \second{0.902} & 0.884 & 0.938 & \best{0.9127} \\
    \textbf{\shikuang{} ($T{=}2$)} & \textbf{Ours} & \second{73.8} & \second{0.9732} & 4.246 & 2.644 & 0.8269 & 4.05 & \second{0.928} & \best{0.903} & 0.875 & 0.920 & 0.9064 \\
    \textbf{\shikuang{} ($T{=}1$)} & \textbf{Ours} & \best{89.3} & 0.9718 & 4.294 & 2.667 & 0.8239 & 4.12 & \best{0.933} & 0.900 & 0.895 & 0.921 & \second{0.9123} \\
    \bottomrule
  \end{tabular}}
\end{table}

\begin{figure}[!htbp]
  \centering
  \includegraphics[width=0.90\textwidth]{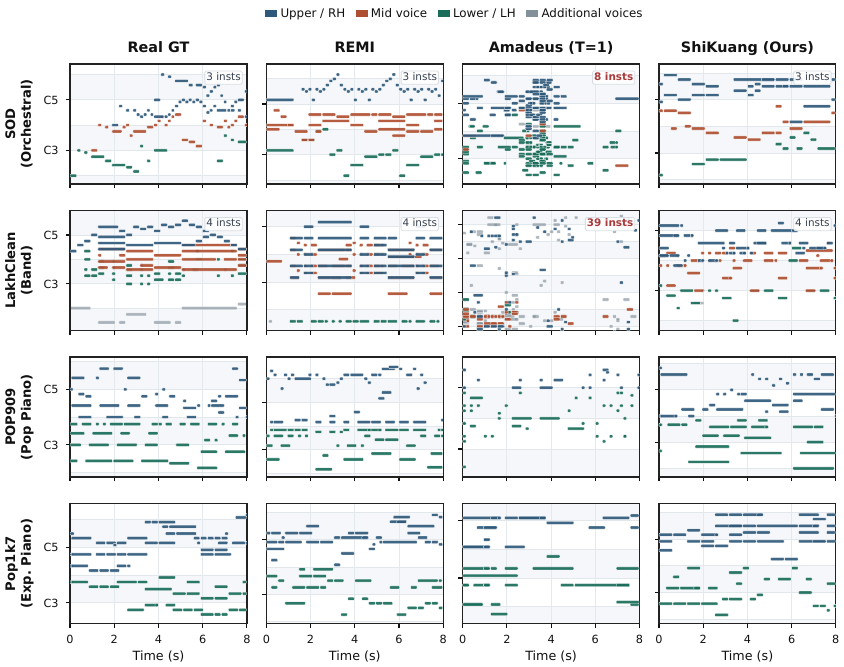}
  \caption{\textbf{Unconditional piano-roll gallery across all four corpora.} Eight-second excerpts comparing validation music (\emph{Real GT}), REMI, \amadeusfix{} ($T{=}1$), and \shikuang{}. Multi-track rows (SOD, LakhClean) color the top three voices by register and report active instrument counts; piano rows (POP909, Pop1k7) distinguish right-hand ($\ge\mathrm{C4}$) and left-hand ($<\mathrm{C4}$) registers. \amadeusfix{} exhibits dense polyphonic bursts and instrument scatter (39 instruments on LakhClean), whereas \shikuang{} matches the multi-voice phrasing and density of real pieces. Additional independent-seed galleries, comparisons against Compound Word, MMT, and NMT, a 16-sample \shikuang{} showcase, and extended MidiCaps examples appear in \cref{app:galleries}.}
  \label{fig:app_uncond}
\end{figure}

\appsection{hparams}

\begin{algorithm}[!htbp]
  \caption{\shikuang{} Slice-Level Parallel Polyphonic Diffusion Sampling with Permanent Locking \& Zero-Shot Clamping}
  \label{alg:sample}
  \begin{algorithmic}[1]
    \STATE {\bfseries Input:} Outer state $\mathbf{h}_t$, harmonic plan $\mathbf{p}_t$, bar anchor $\mathbf{h}_{\mathrm{bar}(t)}$, global/text plan $\mathbf{m}$, prev-slice notes $\{\mathbf{v}_{t-1,k}\}$, polyphony $K_t$, steps $T$, optional user-clamped grid $(\mathbf{N}^{\mathrm{init}}, \mathcal{U}_{\mathrm{lock}})$, optional corrector flag.
    \STATE Assemble $\mathrm{M}^3$ memory $\mathbf{M}_t \leftarrow [\tilde{\mathbf{h}}_t, \tilde{\mathbf{p}}_t, \tilde{\mathbf{h}}_{\mathrm{bar}(t)}, \tilde{\mathbf{m}}, \{\tilde{\mathbf{v}}_{t-1,k}\}]$.
    \STATE Initialize active grid $\mathbf{N}_t \leftarrow \mathbf{N}^{\mathrm{init}}$ on $\mathcal{U}_{\mathrm{lock}}$ and \texttt{[MASK]} on remaining active cells $\mathcal{M} \leftarrow \mathcal{A}_{K_t} \setminus \mathcal{U}_{\mathrm{lock}}$.
    \FOR{$s = 1$ {\bfseries to} $T$}
      \IF{$|\mathcal{M}| = 0$} \STATE \textbf{break} \ENDIF
      \STATE Compute mask ratio $u_s \leftarrow \mathrm{clip}(|\mathcal{M}| / |\mathcal{A}_{K_t}|,\, 0.1,\, 1.0)$.
      \STATE Predict parallel attribute logits $\{\mathbf{z}^{(k,a)}\} \leftarrow \mathrm{DiffDecoder}(\mathbf{N}_t, \mathcal{M}, u_s, \mathbf{M}_t)$.
      \STATE Apply temperature $\tau$ and top-$p$ filtering; sample candidates $\hat{N}_{k,a} \sim \mathrm{Cat}(\mathbf{p}^{(k,a)})$ and compute margin score $m_{k,a} = p^{(k,a)}_{(1)} - p^{(k,a)}_{(2)}$ for $(k,a) \in \mathcal{M}$.
      \STATE Select subset $\mathcal{S}_s \subseteq \mathcal{M}$ of top-$\lceil |\mathcal{M}| / (T - s + 1) \rceil$ cells by $m_{k,a}$ (all remaining cells when $s = T$).
      \STATE \textbf{Permanent lock:} $\mathbf{N}_t[\mathcal{S}_s] \leftarrow \hat{\mathbf{N}}[\mathcal{S}_s]$;\quad $\mathcal{M} \leftarrow \mathcal{M} \setminus \mathcal{S}_s$.
    \ENDFOR
    \IF{corrector enabled (\texttt{+corr1})}
      \STATE Re-mask lowest-margin $20\%$ unlocked cells $\mathcal{R} \subseteq \mathcal{A}_{K_t} \setminus \mathcal{U}_{\mathrm{lock}}$ and run one parallel bidirectional fill step.
    \ENDIF
    \STATE {\bfseries Output:} Decoded polyphonic slice $\mathbf{N}_t \in \mathbb{N}^{K_t \times A}$.
  \end{algorithmic}
\end{algorithm}

\begin{table}[!htbp]
  \centering
  \caption{Complete model architecture and optimization hyperparameters for \shikuang{} (unconditional) and \tshikuang{} (MidiCaps). Note that all four unconditional benchmarks share the exact same loss weights and optimization schedule with zero per-dataset retuning.}
  \label{tab:app_hparams}
  \vspace{3pt}
  \small
  \resizebox{\textwidth}{!}{%
  \begin{tabular}{l ll}
    \toprule
    \textbf{Hyperparameter} & \textbf{\shikuang{} (Unconditional: SOD / Lakh / POP909 / Pop1k7)} & \textbf{\tshikuang{} (MidiCaps Text-to-MIDI)} \\
    \midrule
    Trainable Parameters & $127.3\mathrm{M}$--$127.7\mathrm{M}$ & $164.0\mathrm{M}$ (frozen Flan-T5-Base encoder) \\
    Outer Time Decoder & 12 layers, $D{=}768$, 12 heads, SwiGLU $d_{\mathrm{ff}}{=}2048$, RoPE & 12 layers + Text Cross-Attn, $D{=}768$, 12 heads \\
    Inner Diffusion Decoder & 4 bidirectional layers, $D{=}768$, 12 heads, $\mathrm{M}^3$ Cross-Attn & 4 bidirectional layers, $D{=}768$, 12 heads, $\mathrm{M}^3$ \\
    Global Conditioning & Strictly causal running $m_{\mathrm{glob}}(t)$ & Self-sup 2-query \texttt{TextSongPlanHead} + $10\%$ CFG drop \\
    Slice Window / Grid & $L{=}512$ slices, $K_{\max}{=}16$, $A{=}3$ (\texttt{inst, pitch, dur}) & $L{=}512$ slices, $K_{\max}{=}16$, $A{=}4$ (+\texttt{vel}) \\
    Loss Weights & $\mathcal{L}_{\mathrm{diff}} + 0.5\mathcal{L}_{\mathrm{hdr}} + 0.1\mathcal{L}_{\mathrm{fut}}$ & $\mathcal{L}_{\mathrm{diff}} + 0.5\mathcal{L}_{\mathrm{hdr}} + 0.1\mathcal{L}_{\mathrm{fut}} + 0.25\mathcal{L}_{\mathrm{plan}}$ \\
    Future chord heads & Outer layer 4, offsets $1,4,8$ onsets & Outer layer 4, offsets $1,4,8$ onsets \\
    Song plan loss & --- & $\mathcal L_{\mathrm{plan}}=5\mathcal L_{\mathrm{roster}}+\mathcal L_{\mathrm{pc}}$ \\
    Training profile & Running statistics & Target or detached prediction, each with probability $0.5$ \\
    Meter and tempo (MidiCaps) & --- & Equal weights for sequence-wide and first nonzero event losses \\
    Masking Schedule & $u \sim \mathrm{Uniform}(0.1, 1.0)$, $p_{\mathrm{full}}{=}0.15$ & $u \sim \mathrm{Uniform}(0.1, 1.0)$, $p_{\mathrm{full}}{=}0.15$ \\
    Optimizer / LR / Precision & AdamW ($\beta{=}(0.9, 0.95)$, wd $0.05$), Cosine $3{\times}10^{-4}$, BF16 & AdamW, Cosine $3{\times}10^{-4}$, BF16, 2$\times$A800 Gloo DDP \\
    Effective Batch / Steps & $\text{eff\_bs}{=}32$, $4\mathrm{k}$ (SOD/Lakh) / $2\mathrm{k}$ (909) / $2.5\mathrm{k}$ (1k7) & $\text{eff\_bs}{=}32$ ($8\times 2\times 2$), $10{,}000$ steps ($4.2$h) \\
    EMA / Sampling Defaults & $\mathrm{EMA}{=}0.9985$, $\tau{=}1.00$, top-$p{=}0.98$, margin schedule & $\mathrm{EMA}{=}0.9985$, $\mathrm{CFG}{=}1.5$, $\tau{=}0.95$, top-$p{=}0.95$ \\
    \bottomrule
  \end{tabular}}
\end{table}

\begin{table}[!htbp]
  \centering
  \caption{Matched unconditional training configuration and best validation convergence across all six model families and four corpora. Every model uses AdamW ($\beta{=}(0.9,0.95)$), cosine peak LR $3{\times}10^{-4}$, effective batch size $32$, BF16 precision, and identical update budgets ($4\mathrm{k}$ on SOD/LakhClean, $2\mathrm{k}$ on POP909, $2.5\mathrm{k}$ on Pop1k7).}
  \label{tab:app_baseline_train}
  \vspace{3pt}
  \setlength{\tabcolsep}{3.4pt}
  \scriptsize
  \resizebox{\textwidth}{!}{%
  \begin{tabular}{l r l l cccc}
    \toprule
    \textbf{Model Family} & \textbf{Params} & \textbf{Architecture} & \textbf{Context Window (Tokens / Approx.\ Notes)} & \textbf{SOD Best (Val)} & \textbf{Lakh Best (Val)} & \textbf{POP909 Best (Val)} & \textbf{Pop1k7 Best (Val)} \\
    \midrule
    REMI & 127.6--127.9M & 18L RoPE+SwiGLU AR & 2,048 flat (${\sim}650$ notes; 1,024 piano) & 2k (0.610) & 4k (0.500) & 500 (1.228) & 1k (1.237) \\
    Compound Word & 128.9--129.0M & 18L RoPE+SwiGLU, type-cond & 1,024 compound (1,024 notes) & 2k (0.442) & 4k (0.356) & 500 (0.912) & 500 (0.838) \\
    MMT & 127.6--127.9M & 18L RoPE+SwiGLU, parallel heads & 1,024 compound (1,024 notes) & 2k (0.515) & 4k (0.418) & 500 (1.013) & 500 (0.952) \\
    NMT & 112.1--112.5M & 12L X-Trans + 3L CrossAttn sub & 1,024 shifted nb5 (1,024 notes) & 4k (0.422) & 4k (0.383) & 1k (0.780) & 1.5k (0.744) \\
    \amadeusfix{} & 127.1--127.5M & 12L X-Trans + 3L DiffDecoder & 1,024 shifted nb5 (1,024 notes) & 4k (1.841$^*$) & 4k (1.654$^*$) & 2k (1.721$^*$) & 2.5k (1.775$^*$) \\
    \textbf{\shikuang{}} & 127.3--127.7M & 12L outer + 4L inner $\mathrm{M}^3$ diff & 512 slices (957--1,843 notes) & 3k (0.826) & 4k (0.777) & 500 (1.256) & 1k (1.240) \\
    \bottomrule
  \end{tabular}}
  \vspace{2pt}
  \\{\scriptsize $^*$\textsc{Amadeus} validation loss includes $1/p_{\mathrm{mask}}$ importance weighting ($\mathbb{E}[1/\max(p,0.05)]\approx 4.0$), so $1.65$--$1.84$ corresponds to ${\sim}0.41$--$0.46$ unweighted attribute CE.}
\end{table}

\begin{table}[!htbp]
  \centering
  \caption{Sampling and objective variants on SOD and guidance scales on MidiCaps. Results in each block use the indicated checkpoint.}
  \label{tab:app_sampling}
  \vspace{3pt}
  \setlength{\tabcolsep}{4.0pt}
  \setlength{\aboverulesep}{0pt}\setlength{\belowrulesep}{0pt}
  \setlength{\extrarowheight}{1.2pt}\renewcommand{\arraystretch}{1.12}
  \footnotesize
  \resizebox{\textwidth}{!}{%
  \begin{tabular}{ll cccc >{\columncolor{oacol}[\tabcolsep][\dimexpr\tabcolsep-0.4pt]}c | ll ccccc}
    \toprule
    \textbf{SOD Sampling / Loss Ablation} & \textbf{Setting} & \textbf{SC$\uparrow$} & \textbf{Cons$\uparrow$} & \textbf{Poly} & \textbf{Inst} & \oahdr{OA\textsubscript{Avg}$\!\uparrow$} & \textbf{MidiCaps CFG / Steps ($N{=}200$)} & \textbf{Setting} & \textbf{CTS$\uparrow$} & \textbf{TBT$\uparrow$} & \textbf{CK$_{\mathrm{10s}}$} & \textbf{CI$_{\mathrm{Prec}}$} & \textbf{CI$_{\mathrm{F1}}\!\uparrow$} \\
    \midrule
    $E_1$: Permanent Lock ($T{=}4$) & Locked (Ours) & 0.9429 & 0.9177 & \best{3.53} & \best{3.03} & \best{0.8970} & $M_1$: CFG Sweep ($T{=}1$) & $w{=}1.00$ & 98.5 & 82.0 & 30.0 & 74.9 & 71.3 \\
    $E_1$: No-Lock Overwrite ($T{=}4$) & Unlocked & 0.8927 & 0.7915 & 3.98 & 16.92 & 0.7780 & $M_1$: CFG Sweep ($T{=}1$) & $w{=}1.25$ & 99.0 & 84.0 & 46.0 & 78.9 & 76.5 \\
    $E_2$: Unmasking Schedule ($T{=}4$) & Top-1 Conf. & \best{0.9700} & 0.9322 & 3.56 & 2.09 & 0.8154 & $M_1$: CFG Sweep ($T{=}1$) & $w{=}1.50$ & 99.0 & 84.0 & 53.0 & 80.7 & 80.1 \\
    $E_2$: Unmasking Schedule ($T{=}4$) & Gumbel-Margin & 0.9491 & 0.9169 & 3.63 & 3.38 & \best{0.8973} & $M_1$: CFG Sweep ($T{=}1$) & $w{=}1.75$ & \best{99.5} & 83.5 & 59.5 & 82.5 & 82.7 \\
    $E_2$: Unmasking Schedule ($T{=}4$) & Random Order & 0.9393 & 0.9159 & 3.52 & 3.38 & 0.8957 & $M_1$: CFG Sweep ($T{=}1$) & \best{$w{=}2.00$} & \best{99.5} & \best{84.5} & \best{61.5} & \best{83.3} & \best{84.8} \\
    $E_2$: Unmasking Schedule ($T{=}2$) & Conf.\ / Margin / GM & \multicolumn{4}{c}{0.8388 / 0.8666 / \best{0.8903}} & \best{0.8903} & $M_1$: CFG Sweep ($T{=}1$) & $w{=}2.50$ & 99.0 & 82.5 & 58.0 & 82.6 & 84.1 \\
    \midrule
    $E_3$: Steps Curve ($T{=}1/3/6/8$) & $T{=}8$ (Peak) & 0.9520 & 0.9199 & 3.39 & 3.14 & \best{0.9021} & $M_2$: Zero-Plan Counterfactual & $w{=}1.50$ & 100.0 & 81.0 & 24.5 & 29.4 & 29.6 \\
    $E_4$: \texttt{T=4+corr1} (10\% / 20\% / 30\%) & 10\% / 20\% / 30\% & 0.948--0.964 & \best{0.927--0.938} & 3.35 & 2.97 & 0.8965 & $M_3$: Steps ($T{=}2$, $w{=}1.5$) & $T{=}2$ & 99.0 & 84.0 & 46.5 & 80.5 & 78.3 \\
    \midrule
    Loss Ablation ($384/3\mathrm{k}$, $T{=}4$) & Pure ELBO (0 aux) & \multicolumn{4}{c}{T1: 0.8749 $\cdot$ ZS Chord: 0.8327} & 0.8572 & $M_3$: Steps ($T{=}4$, $w{=}1.5$) & $T{=}4$ & 99.0 & 84.0 & 51.5 & 82.8 & 76.9 \\
    Loss Ablation ($384/3\mathrm{k}$, $T{=}4$) & +PC+CC / Full 4-Aux & \multicolumn{4}{c}{0.8561 (2 aux) / 0.8604 (5 aux)} & 0.8604 & $M_3$: Steps ($T{=}8$, $w{=}1.5$) & $T{=}8$ & 99.0 & 84.0 & 53.5 & \best{83.8} & 77.1 \\
    \textbf{Loss Ablation ($384/3\mathrm{k}$, $T{=}4$)} & \textbf{Only $0.1\,\mathcal{L}_{\mathrm{fut}}$ (1 aux)} & \multicolumn{4}{c}{\textbf{T1: 0.8818 $\cdot$ ZS Chord: 0.8462}} & \best{0.8911} & \multicolumn{7}{l}{\emph{\scriptsize Note: $M_1$--$M_3$ evaluated at $\tau{=}0.95, p{=}0.95$; Main Table 2 uses $\tau{=}1.0, p{=}0.96$.}} \\
    \bottomrule
  \end{tabular}}
\end{table}
\begin{table}[!htbp]
  \centering
  \caption{Matched SOD decoders. C1 and C4 report cross-voice consonance with a fixed melody and bass, respectively. C4 also reports the fraction at or above the bass. C2 gives triad adherence and distributional overlap. C3 reports ensemble consonance. Dashes indicate unevaluated settings. Throughput is measured separately over 20 seeds.}
  \label{tab:app_paradigm_full}
  \vspace{3pt}
  \setlength{\tabcolsep}{2.8pt}
  \setlength{\aboverulesep}{0pt}\setlength{\belowrulesep}{0pt}
  \setlength{\extrarowheight}{1.2pt}\renewcommand{\arraystretch}{1.12}
  \scriptsize
  \resizebox{\textwidth}{!}{%
  \begin{tabular}{l r >{\columncolor{oacol}}r r r r r r r r r r >{\columncolor{oacol}[\tabcolsep][\dimexpr\tabcolsep-0.4pt]}c | c c c c}
    \toprule
    \textbf{Inner Paradigm Variant} & \textbf{P(M)} & \oahdr{Spd$\uparrow$} & \textbf{SC$\uparrow$} & \textbf{PE} & \textbf{Cons$\uparrow$} & \textbf{Inst} & $\mathrm{OA}_{\mathrm{PC}}$ & $\mathrm{OA}_{\mathrm{Pi}}$ & $\mathrm{OA}_{\mathrm{Du}}$ & $\mathrm{OA}_{\mathrm{Po}}$ & $\mathrm{OA}_{\mathrm{In}}$ & \oahdr{OA\textsubscript{Avg}$\!\uparrow$} & \textbf{C1 LA} & \textbf{C2 Tr / OA} & \textbf{C3 Cons} & \textbf{C4 BU (Abv)} \\
    \midrule
    Serial Inner AR (Matched) & 127.1 & 63.3 & 0.9618 & 4.19 & 0.9384 & 3.34 & 0.911 & 0.887 & 0.854 & 0.926 & 0.751 & 0.8659 & 87.1\% & 74.4\% / 0.857 & 0.931 & 73.4\% (93.4\%) \\
    \textsc{NAR-Indep} ($T{=}1$) & 127.1 & 137.6 & 0.9436 & 4.45 & 0.8674 & 3.86 & 0.921 & 0.908 & 0.879 & 0.891 & 0.802 & 0.8804 & 72.6\% & 67.9\% / 0.898 & 0.840 & 73.4\% (94.4\%) \\
    \textsc{NAR-Trans} ($T{=}1$, In-Attn OOD) & 127.1 & 140.2 & 0.9393 & 4.40 & 0.8794 & 4.20 & 0.937 & 0.913 & 0.871 & 0.897 & 0.821 & 0.8878 & 72.8\% & 67.7\% / 0.888 & 0.860 & 73.1\% (92.1\%) \\
    \textsc{NAR-Trans} ($T{=}1$, Post-Hoc Clamp) & 127.1 & 140.2 & 0.9393 & 4.40 & 0.8794 & 4.20 & 0.937 & 0.913 & 0.871 & 0.897 & 0.821 & 0.8878 & 73.2\% & 67.7\% / 0.888 & 0.866 & 73.7\% (93.7\%) \\
    \midrule
    \textsc{MaskGIT} Cosine ($T{=}1$) & 127.1 & 128.5 & 0.9328 & 4.47 & 0.8698 & 3.72 & 0.949 & 0.913 & 0.879 & 0.925 & 0.777 & 0.8888 & 81.7\% & 67.9\% / 0.899 & 0.838 & 83.4\% (99.8\%) \\
    \textsc{MaskGIT} Cosine ($T{=}4$) & 127.1 & 84.7 & 0.9684 & 3.69 & 0.9359 & 2.83 & 0.969 & 0.915 & 0.734 & 0.857 & 0.822 & 0.8595 & 84.1\% & 82.7\% / 0.799 & 0.929 & 86.6\% (99.9\%) \\
    \textsc{MaskGIT} Cosine ($T{=}8$) & 127.1 & 64.2 & 0.9740 & 3.43 & 0.9413 & 2.11 & 0.936 & 0.905 & 0.733 & 0.821 & 0.785 & 0.8361 & --- & --- & --- & --- \\
    \textsc{MaskGIT} + Margin ($T{=}1$) & 127.1 & 128.5 & 0.9347 & 4.44 & 0.8668 & 3.95 & 0.923 & 0.910 & 0.880 & 0.910 & 0.786 & 0.8816 & 82.0\% & 68.8\% / 0.890 & 0.845 & 84.8\% (99.9\%) \\
    \textsc{MaskGIT} + Margin ($T{=}4$) & 127.1 & 84.7 & 0.9459 & 4.32 & 0.9061 & 3.33 & 0.983 & 0.947 & 0.847 & 0.936 & 0.809 & 0.9045 & 83.2\% & 66.9\% / 0.855 & 0.890 & 84.8\% (99.8\%) \\
    \textsc{MaskGIT} + Margin ($T{=}8$) & 127.1 & 64.2 & 0.9365 & 4.26 & 0.9143 & 3.44 & 0.943 & 0.908 & 0.858 & 0.918 & 0.807 & 0.8868 & --- & --- & --- & --- \\
    \midrule
    \textbf{\shikuang{} Diffusion ($T{=}1$)} & 127.7 & 137.6 & 0.9406 & 4.39 & 0.8698 & 3.56 & 0.914 & 0.892 & 0.900 & 0.923 & 0.835 & 0.8929 & 82.6\% & 67.9\% / 0.916 & 0.802 & 83.3\% (99.9\%) \\
    \textbf{\shikuang{} Diffusion ($T{=}4$)} & 127.7 & 89.3 & 0.9429 & 4.21 & 0.9177 & 3.03 & 0.960 & 0.921 & 0.889 & 0.907 & 0.808 & 0.8970 & 85.6\% & 69.1\% / 0.890 & 0.867 & 85.9\% (99.8\%) \\
    \textbf{\shikuang{} Diffusion ($T{=}4{+}\mathrm{corr1}$)} & 127.7 & 66.4 & 0.9636 & 3.97 & 0.9312 & 2.97 & 0.927 & 0.889 & 0.861 & 0.931 & 0.806 & 0.8826 & 85.2\% & 73.4\% / 0.875 & 0.881 & 86.2\% (99.9\%) \\
    \textbf{\shikuang{} Diffusion ($T{=}8$)} & 127.7 & 63.8 & 0.9520 & 4.10 & 0.9199 & 3.14 & 0.966 & 0.916 & 0.901 & 0.937 & 0.790 & 0.9021 & --- & --- & --- & --- \\
    \bottomrule
  \end{tabular}}
\end{table}

\appsection{components}
\begin{table}[!htbp]
  \centering
  \caption{MidiCaps on 200 held-out captions evaluated in the same NVIDIA A800 environment. $\ddagger$ indicates coverage with 27.36 instruments per piece. We report precision and F1 alongside coverage.}
  \label{tab:midicaps}
  \vspace{3pt}
  \setlength{\tabcolsep}{2.8pt}
  \setlength{\aboverulesep}{0pt}\setlength{\belowrulesep}{0pt}
  \setlength{\extrarowheight}{1.2pt}\renewcommand{\arraystretch}{1.12}
  \scriptsize
  \resizebox{\textwidth}{!}{%
  \begin{tabular}{ll r >{\columncolor{oacol}}r >{\columncolor{oacol}}r r r r c c r r r r r}
    \toprule
    \textbf{Model} & \textbf{Venue} & \textbf{Params} & \oahdr{$B{=}1$ Spd} & \oahdr{$B{=}16$} & \textbf{CTS$\uparrow$} & \textbf{TBT$\uparrow$} & \textbf{CK$_{\mathrm{10s/full}}\!\uparrow$} & \textbf{CI$_{\mathrm{full/Top5}}\!\uparrow$} & \textbf{CI$_{\mathrm{Prec}}\!\uparrow$} & \textbf{CI$_{\mathrm{F1}}\!\uparrow$} & \textbf{CI$_{\mathrm{Jacc}}\!\uparrow$} & \textbf{Inst} & \textbf{SC$\uparrow$} & \textbf{PE/PCE} \\
    \midrule
    Amadeus-S ($T{=}8$) & ACL'26 & 170.5M & 19.1 & 223.9 & 97.00 & 68.00 & 44.50 / 67.00 & 25.50 / 20.50 & 75.91 & 72.29 & 60.81 & 4.19 & 0.9472 & 3.98 / 2.63 \\
    Amadeus-S ($T{=}4$) & ACL'26 & 170.5M & 28.7 & 307.5 & 98.00 & 72.50 & 47.50 / 54.50 & 35.50 / 18.00 & 68.68 & 68.58 & 56.42 & 5.85 & 0.9312 & 4.22 / 2.73 \\
    Amadeus-S ($T{=}1$) & ACL'26 & 170.5M & 45.3 & 445.9 & 94.00 & 66.50 & 39.50 / 50.00 & 83.50$^\ddagger$ / 26.50 & 30.43 & 39.83 & 29.26 & 27.36 & 0.9154 & 4.71 / 2.78 \\
    \midrule
    \textbf{\tshikuang{} ($T{=}4$)} & \textbf{Ours} & \best{164.0M} & 66.7 & 1,353.0 & \best{99.00} & \best{84.50} & 50.00 / 59.00 & 53.50 / 32.50 & \best{78.28} & 76.99 & 67.08 & 5.50 & \best{0.9774} & 3.57 / 2.38 \\
    \textbf{\tshikuang{} ($T{=}2$)} & \textbf{Ours} & \best{164.0M} & \second{92.2} & \second{1,904.5} & \best{99.00} & \best{84.50} & 46.50 / 64.00 & \second{64.00} / \best{39.00} & 74.09 & 76.74 & 66.14 & 6.37 & 0.9724 & 3.81 / 2.48 \\
    \textbf{\tshikuang{} ($T{=}1$)} & \textbf{Ours} & \best{164.0M} & \best{131.9} & \best{2,272.0} & \best{99.00} & \best{84.50} & \best{57.50} / \best{70.00} & \best{67.00} / \best{39.00} & 75.82 & \best{78.62} & \best{68.86} & 6.06 & 0.9680 & 3.87 / 2.51 \\
    \bottomrule
  \end{tabular}}
\end{table}

\begin{table}[!htbp]
  \centering
  \caption{Control on 32 validation pieces per corpus and 32 MidiCaps prompts. Lead preservation measures the locked notes. L-A measures consonance with generated accompaniment. The SOD results use four steps and one correction pass.}
  \label{tab:zeroshot}
  \vspace{1pt}
  \setlength{\tabcolsep}{3.4pt}
  \renewcommand{\arraystretch}{0.88}
  \scriptsize
  \resizebox{\textwidth}{!}{%
  \begin{tabular}{l lll | l cc}
    \toprule
    \textbf{Dataset} & \textbf{ZS Accompaniment (Lead=100\%)} & \textbf{ZS Time-Varying Chord} & \textbf{ZS Ensemble (Fl+Vn+Vc)} & \textbf{MidiCaps Attr.} & \textbf{Amadeus-S ($T{=}8$)} & \textbf{\tshikuang{} ($T{=}4$)} \\
    \midrule
    SOD       & Lead \best{100\%}, L-A 85.2\%, OA 0.866 & Triad \best{73.4\%}$^\dagger$, Sc \best{95.5\%}$^\dagger$, OA 0.875 & Adh \best{100\%}, SC 0.948, Inst 3.00 & Unconstrained & SC 0.9305 & SC \best{0.9765} \\
    LakhClean & Lead \best{100\%}, SC 0.947, OA 0.854 & Scale 91.5\%, Cons 0.877, OA 0.848 & Adh \best{100\%}, SC \best{0.990}, Cons \best{0.943} & Inst = Piano & 100\% / SC 0.9378 & \best{100\%} / SC \best{0.9890} \\
    POP909    & Lead \best{100\%}, SC 0.975, OA 0.812 & Triad 78.8\%, Sc \best{98.4\%}, OA \best{0.920} & \emph{(single-piano corpus)} & Tempo = 153 & 100\% / SC 0.9498 & \best{100\%} / SC \best{0.9827} \\
    Pop1k7    & Lead \best{100\%}, L-A 83.3\%, Cons \best{0.861}$^\dagger$ & Triad 75.4\%, Sc 98.2\%, OA 0.858 & \emph{(single-piano corpus)} & Vel = 60 & 100\% / SC 0.9615 & \best{100\%} / SC \best{0.9806} \\
    \multicolumn{4}{l|}{\emph{\scriptsize $^\dagger$Exceeds ground-truth validation pieces (SOD GT chord triad/scale: 72.5\%/94.2\%; Pop1k7 GT Cons: 0.853).}} & Chord = C7 & 100\% / SC \best{0.9702} & \best{100\%} / SC 0.9413 \\
    \bottomrule
  \end{tabular}}
  \vspace{-10pt}
\end{table}
\begin{table}[!htbp]
  \centering
  \caption{Cumulative component comparisons. SOD uses 4,000 updates. MidiCaps uses 3,000 updates for the first four rows and 10,000 for the final pair. The zero-plan intervention uses the trained model with its song profile set to zero.}
  \label{tab:ablations}
  \vspace{1pt}
  \setlength{\tabcolsep}{2.4pt}
  \setlength{\aboverulesep}{0pt}\setlength{\belowrulesep}{0pt}
  \setlength{\extrarowheight}{1.0pt}\renewcommand{\arraystretch}{1.02}
  \scriptsize
  \resizebox{0.66\textwidth}{!}{%
  \begin{tabular}{l ccccc}
    \toprule
    \textbf{(a) SOD components ($512 / 4\mathrm{k}$)} & \textbf{T4 Cons} & \textbf{T1 Cons} & \oahdr{T4 OA} & \oahdr{T1 OA} & \textbf{ZS Chord} \\
    \midrule
    $M_0$: Bare Polyphonic Diffusion & 0.8837 & 0.7556 & \cellcolor{oacol}0.8825 & \cellcolor{oacol}0.8899 & 31.6\% \\
    $+A$: + Explicit Harmonic Plan ($\mathrm{chord}_t$) & 0.8972 & \best{0.8640} & \cellcolor{oacol}0.8861 & \cellcolor{oacol}0.8848 & \best{70.1\%} \\
    $+B_1$: + Voice-Leading ($\{v_{t-1,k}\}$) & 0.9055 & 0.8600 & \cellcolor{oacol}0.8847 & \cellcolor{oacol}0.8686 & 70.6\% \\
    $+B_2$: + Bar-Start Anchor ($h_{\mathrm{bar}}$) & 0.9154 & 0.8624 & \cellcolor{oacol}0.8883 & \cellcolor{oacol}0.8897 & 70.1\% \\
    $+C$: + Causal Global Mem ($m_{\mathrm{glob}}$) & 0.9161 & \best{0.8705} & \cellcolor{oacol}0.8915 & \cellcolor{oacol}0.8823 & 72.3\% \\
    $+D$: + Future Plan ($0.1\,\mathcal{L}_{\mathrm{fut}}$) & 0.9101 & 0.8677 & \cellcolor{oacol}0.8929 & \cellcolor{oacol}0.8921 & 69.9\% \\
    \emph{\quad ($+D$ Raw Weights, No EMA)} & \emph{0.9190} & \emph{0.8723} & \cellcolor{oacol}\emph{0.8575} & \cellcolor{oacol}\emph{0.8787} & \emph{74.7\%} \\
    \textbf{$+E$: + Full-Mask ($p_{\mathrm{full}}{=}0.15$, Full)} & \best{0.9177} & 0.8698 & \cellcolor{oacol}\best{0.8970} & \cellcolor{oacol}\best{0.8929} & \best{73.4\%} \\
    \midrule
    \textbf{(b) MidiCaps components ($N{=}200$)} & \textbf{CTS$\uparrow$} & \textbf{TBT$\uparrow$} & \textbf{CK$_{\mathrm{10s}}$} & \textbf{CI$_{\mathrm{full}}$} & \textbf{CI$_{\mathrm{F1}}\!\uparrow$} \\
    \midrule
    $T_0$: Base Text ($3\mathrm{k}$, $m_{\mathrm{glob}}$, Unif.\ CE) & 88.0 & 34.0 & 32.5 & 9.5 & 38.8 \\
    $+F$: + Slice-0 Event CE ($3\mathrm{k}$, $w{=}1.0$) & 98.0 & \best{79.0} & 11.0 & 5.5 & 23.9 \\
    $+G$: + \texttt{TextSongPlanHead} ($3\mathrm{k}$, $w{=}1.0$) & 98.0 & 80.0 & 30.5 & 48.5 & 54.4 \\
    $+H$: + CFG $1.5$ ($3\mathrm{k}$, $T{=}4$) & \best{99.5} & 80.5 & 41.0 & 54.0 & 66.0 \\
    \textbf{Full \tshikuang{} ($10\mathrm{k}$, $T{=}1$, $w{=}1.5$)} & 99.0 & \best{84.5} & \best{57.5} & \best{67.0} & \best{78.6} \\
    \emph{Counterfactual: Zero Plan ($10\mathrm{k}$, $T{=}1$)} & \emph{100.0} & \emph{81.0} & \emph{24.5} & \emph{7.5} & \emph{29.6} \\
    \bottomrule
  \end{tabular}}
  \vspace{-4pt}
\end{table}

\begin{figure}[p]
  \centering
  \includegraphics[width=0.73\textwidth]{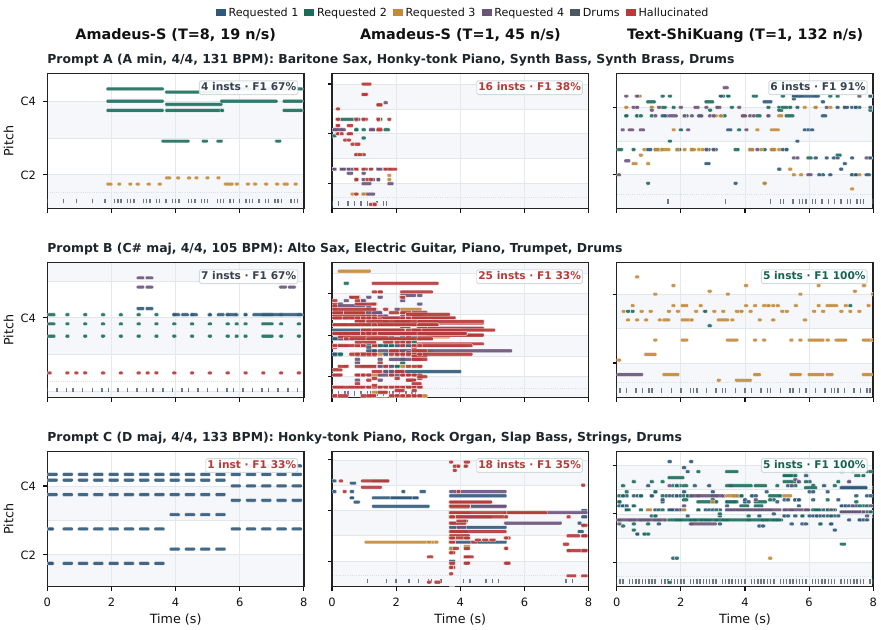}
  \caption{\textbf{Paired held-out Text-to-MIDI generations on identical MidiCaps prompts.} Eight-second active excerpts across three strictly unseen test captions comparing \textsc{Amadeus-S} ($T{=}8$ and $T{=}1$) against \tshikuang{} ($T{=}1$); corner badges report instrument count and F1 over the first 16 seconds. Requested instruments are colored by track (drums along the bottom lane); crimson exclusively marks unrequested, hallucinated instruments. Dropping \textsc{Amadeus-S} to one step triggers severe instrument hallucination (16--25 instruments) and stalls, whereas one-step \tshikuang{} realizes the requested ensemble at 131.9 notes/s.}
  \label{fig:app_midicaps}
\par\medskip
  \includegraphics[width=0.84\textwidth]{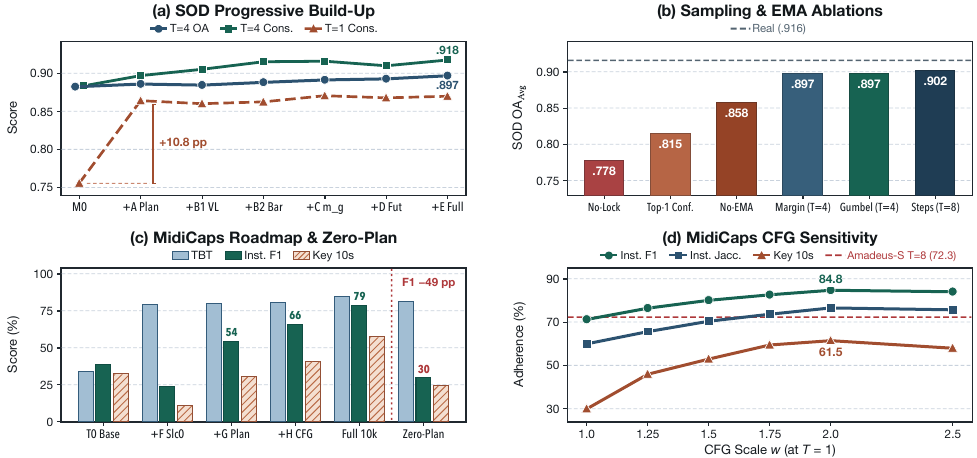}
  \caption{\textbf{Component ablations, diffusion sampling mechanisms, and guidance sensitivity.} (a) Cumulative SOD build-up from bare polyphonic diffusion ($M_0$) to the full model ($+E$); adding the explicit harmonic plan ($+A$) raises one-step consonance by 10.8 points. (b) Effect of permanent locking, unmasking schedule, EMA, and step scaling on SOD. (c) Matched 3k-update MidiCaps progression and zero-plan intervention ($-49$ points in instrument F1). (d) Classifier-free guidance scale sweep ($w\in[1.0,2.5]$) at $T{=}1$, peaking at $w{=}2.0$ (84.8\% F1).}
  \label{fig:app_ablations}
\end{figure}

\appsection{hardening}
The fraction of slices reaching the 16-row capacity is 0\% on POP909 and Pop1k7, 0.290\% on LakhClean, 0.418\% on SOD, and 0.927\% across 107.4 million MidiCaps slices. The following comparisons examine joint feature statistics, repeated sampling, and long generations. For caption conditioning, the paired tests use the same 500 prompts for both systems, while the 1,000-prompt sweep compares decoding budgets within \tshikuang{}.
\begin{table}[!htbp]
  \centering
  \caption{Higher-order musical structure ($N{=}256$ per model), multivariate $\mathrm{FMD}\!\downarrow$, 2nd-order chord-progression bigram $\mathrm{JSD}_{\mathrm{chord2}}\!\downarrow$, rhythmic $\mathrm{OA}_{\mathrm{IOI}}\!\uparrow$, skyline voice-leading step ($\mathrm{VL}$, target=GT), structureness ($\mathrm{SI}_{\mathrm{s}}/\mathrm{SI}_{\mathrm{l}}$), and exact training-set melodic interval $n$-gram memorization ($\mathrm{Mem}@12 / \mathrm{Mem}@16$) across all four unconditional benchmarks.}
  \label{tab:app_higher_order}
  \vspace{2pt}
  \setlength{\tabcolsep}{3.0pt}
  \scriptsize
  \resizebox{\textwidth}{!}{%
  \begin{tabular}{ll r r r r c c | ll r r r r c c}
    \toprule
    \textbf{Dataset} & \textbf{Model} & \textbf{FMD$\downarrow$} & \textbf{JSD$_{\mathrm{ch2}}\!\downarrow$} & \textbf{OA$_{\mathrm{IOI}}\!\uparrow$} & \textbf{VL} & \textbf{SI$_{\mathrm{s/l}}$} & \textbf{Mem@12/16} & \textbf{Dataset} & \textbf{Model} & \textbf{FMD$\downarrow$} & \textbf{JSD$_{\mathrm{ch2}}\!\downarrow$} & \textbf{OA$_{\mathrm{IOI}}\!\uparrow$} & \textbf{VL} & \textbf{SI$_{\mathrm{s/l}}$} & \textbf{Mem@12/16} \\
    \midrule
    \multirow{8}{*}{\textbf{SOD}}
    & Validation & --- & --- & --- & 5.27 & .96/.95 & 18.9 / 16.8\% &
    \multirow{8}{*}{\textbf{Lakh}}
    & Real vs. real & 2.75 & .1265 & .9242 & 9.76 & .99/.99 & 20.8 / 18.1\% \\
    & REMI & 6.44 & .0584 & .9154 & 4.37 & .97/.96 & 18.5 / 14.8\% &
    & REMI & 8.65 & .1065 & \best{.9366} & 7.22 & .99/.99 & 15.6 / 11.5\% \\
    & Compound Word & 10.67 & .0865 & .8245 & 4.70 & .95/.93 & 8.7 / 5.8\% &
    & Compound Word & 8.10 & .1062 & .8875 & 7.28 & .96/.95 & 4.9 / 3.0\% \\
    & MMT & 13.75 & .0535 & .8100 & 6.20 & .94/.92 & 11.5 / 9.3\% &
    & MMT & 178.7 & .1220 & .7979 & 8.75 & .82/.80 & 1.9 / 1.3\% \\
    & NMT & 21.67 & .0529 & \best{.9312} & 3.36 & .98/.97 & 27.5 / 20.6\% &
    & NMT & 37.66 & .1317 & .8987 & 5.90 & .99/.98 & 30.0 / 25.8\% \\
    & \amadeusfix{} ($T{=}5$) & 67.82 & .0946 & .8295 & 7.65 & .88/.87 & 0.0 / 0.0\% &
    & \amadeusfix{} ($T{=}5$) & 48.01 & .1378 & .9257 & 10.9 & .92/.90 & 0.2 / 0.0\% \\
    & \textbf{\shikuang{} ($T{=}4$)} & \best{3.44} & \best{.0445} & .9137 & 4.93 & .96/.95 & 6.8 / 4.7\% &
    & \textbf{\shikuang{} ($T{=}2$)} & \best{6.14} & .0986 & .8623 & 8.53 & .97/.98 & 4.0 / 1.9\% \\
    & \textbf{\shikuang{} ($T{=}2$)} & 3.62 & .0460 & .9120 & \best{5.28} & .95/.94 & 4.3 / 3.1\% &
    & \textbf{\shikuang{} ($T{=}1$)} & 6.33 & \best{.0985} & .8179 & 8.19 & .97/.97 & 8.1 / 6.1\% \\
    \midrule
    \multirow{8}{*}{\textbf{POP909}}
    & Real vs. real & 2.66 & .0939 & .9696 & 8.55 & .97/.98 & 1.38 / 1.31\% &
    \multirow{8}{*}{\textbf{Pop1k7}}
    & Real vs. real & 1.08 & .0915 & .9674 & 8.99 & .96/.97 & 0.54 / 0.18\% \\
    & REMI & \best{3.36} & .0696 & .7086 & 8.83 & .95/.95 & 0.01 / 0.00\% &
    & REMI & \best{1.06} & .0483 & \best{.9663} & 9.06 & .96/.96 & 0.97 / 0.60\% \\
    & Compound Word & 26.88 & .1060 & .7917 & 7.95 & .96/.95 & 0.01 / 0.00\% &
    & Compound Word & 1.88 & .0555 & .9097 & 7.28 & .96/.96 & 0.59 / 0.19\% \\
    & MMT & 28.00 & .1222 & .9184 & 8.89 & .94/.94 & 0.52 / 0.31\% &
    & MMT & 6.29 & .0794 & .8083 & 10.7 & .95/.95 & 0.62 / 0.14\% \\
    & NMT & 7.80 & .0906 & \best{.9477} & 9.19 & .95/.96 & 0.00 / 0.00\% &
    & NMT & 8.12 & .0859 & .9242 & 7.31 & .97/.97 & 4.48 / 2.67\% \\
    & \amadeusfix{} ($T{=}5$) & 29.27 & .1224 & .9020 & 9.09 & .91/.91 & 0.00 / 0.00\% &
    & \amadeusfix{} ($T{=}5$) & 2.56 & .0615 & .9292 & 7.35 & .95/.95 & 2.96 / 1.49\% \\
    & \textbf{\shikuang{} ($T{=}4$)} & 7.28 & .0523 & .7771 & 8.90 & \best{.96/.96} & 0.01 / 0.00\% &
    & \textbf{\shikuang{} ($T{=}4$)} & 1.97 & \best{.0301} & .9417 & \best{9.02} & .96/.96 & 1.05 / 0.53\% \\
    & \textbf{\shikuang{} ($T{=}1$)} & 7.68 & \best{.0485} & .7808 & \best{8.61} & .95/.96 & 0.00 / 0.00\% &
    & \textbf{\shikuang{} ($T{=}1$)} & 2.36 & .0368 & .9461 & 8.72 & .96/.96 & 0.85 / 0.31\% \\
    \bottomrule
  \end{tabular}}
\end{table}

\begin{table}[!htbp]
  \centering
  \caption{\textbf{Left:} Multi-seed statistical robustness ($N{=}256$, four independent $64$-piece seeds + $2{,}000$-resample bootstrap 95\% CIs) on SOD and LakhClean; 4-seed means match \cref{tab:grandslam,tab:app_sod,tab:app_lakh} exactly. \textbf{Right:} $4{,}096$-note target length on SOD ($N{=}32$ pieces) comparing chronological Q1 vs.\ Q4 consonance, scale consistency, key drift, orchestration drift, and total time for 32 pieces ($B=16$ for \shikuang{}, $B=8$ for the baselines).}
  \label{tab:app_hardening_ci}
  \vspace{2pt}
  \setlength{\tabcolsep}{3.0pt}
  \setlength{\aboverulesep}{0pt}\setlength{\belowrulesep}{0pt}
  \setlength{\extrarowheight}{1.2pt}\renewcommand{\arraystretch}{1.12}
  \scriptsize
  \resizebox{\textwidth}{!}{%
  \begin{tabular}{ll >{\columncolor{oacol}}c cc c | l c cccc c}
    \toprule
    \textbf{Corpus} & \textbf{Model ($N{=}256$)} & \oahdr{4-Seed OA\textsubscript{Avg}} & \textbf{Pooled 256 (95\% CI)} & \textbf{Cons} & \textbf{Boot.\ $p$} & \textbf{SOD 4,096-Note Model} & \oahdr{Time$\downarrow$} & \textbf{Cons Q1$\to$Q4} & \textbf{SC Q1$\to$Q4} & \textbf{KeyDrift$\downarrow$} & \textbf{InstDrift$\downarrow$} & \textbf{$\Delta$Cons} \\
    \midrule
    \multirow{5}{*}{\textbf{SOD}}
    & Compound Word & $0.8653{\pm}.0194$ & $0.8827$ $[.860,.889]$ & $.8845$ & --- & Compound Word & \cellcolor{oacol}272s & $.905\!\to\! .818$ & $.926\!\to\! .921$ & .1293 & .1105 & $-0.087$ \\
    & REMI & $0.8630{\pm}.0092$ & $0.8884$ $[.864,.893]$ & $.9096$ & --- & REMI & \cellcolor{oacol}1097s & $.933\!\to\! .878$ & $.947\!\to\! .964$ & .1370 & .0915 & $-0.056$ \\
    & \textbf{\shikuang{} ($T{=}4$)} & $0.8944{\pm}.0141$ & \best{$0.9164$} $[.897,.919]$ & $.9111$ & $.0015^*$ & \textbf{\shikuang{} ($T{=}4$)} & \cellcolor{oacol}219s & $.909\!\to\! .894$ & $.938\!\to\! .977$ & .1342 & \best{.0680} & $-0.015$ \\
    & \textbf{\shikuang{} ($T{=}2$)} & \best{$0.9000{\pm}.0069$} & $0.9161$ $[.898,.920]$ & $.8836$ & $.0015^*$ & \textbf{\shikuang{} ($T{=}1$)} & \cellcolor{oacol}\best{121s} & $.877\!\to\! .885$ & $.944\!\to\! .974$ & \best{.0746} & .1044 & \best{$+0.008$} \\
    & \textbf{\shikuang{} ($T{=}1$)} & $0.8924{\pm}.0082$ & $0.9126$ $[.895,.920]$ & $.8776$ & $.0020^*$ & \multicolumn{7}{l}{\emph{$^*$SOD one-sided bootstrap $p$ vs.\ REMI (all three budgets $p{<}10^{-4}$ vs.\ Compound Word \& \textsc{Amadeus}).}} \\
    \midrule
    \multirow{5}{*}{\textbf{Lakh}}
    & Compound Word & $0.8693{\pm}.0144$ & $0.8831$ $[.862,.893]$ & $.8701$ & --- & \multicolumn{7}{l}{All four corpora share the exact same four sampling seeds ($N{=}256$) across all six model families.} \\
    & REMI & \best{$0.8860{\pm}.0057$} & \best{$0.9173$} $[.892,.919]$ & $.9154$ & --- & \multicolumn{7}{l}{On POP909, \shikuang{} ($T{=}4$) reaches $0.9195{\pm}.0043$ (Pooled $0.9260$, $p{<}10^{-4}$ vs.\ REMI $0.8876$).} \\
    & \textbf{\shikuang{} ($T{=}4$)} & $0.8677{\pm}.0147$ & $0.8917$ $[.870,.898]$ & $.8838$ & --- & \multicolumn{7}{l}{On Pop1k7, \shikuang{} ($T{=}4$) reaches $0.9127{\pm}.0092$ (Pooled $0.9260$) vs.\ REMI $0.9108{\pm}.0128$.} \\
    & \textbf{\shikuang{} ($T{=}2$)} & $0.8658{\pm}.0214$ & $0.8917$ $[.870,.896]$ & $.8701$ & --- & \multicolumn{7}{l}{On LakhClean, \shikuang{} ($T{=}2/1$) leads joint FMD ($6.14/6.33$ vs.\ REMI $8.65$ \& NMT $37.66$).} \\
    & \textbf{\shikuang{} ($T{=}1$)} & $0.8615{\pm}.0219$ & $0.8848$ $[.862,.889]$ & $.8479$ & --- & \multicolumn{7}{l}{Across all four corpora, \shikuang{} leads 4-dataset mean OA at every budget ($T{=}4,2,1$).} \\
    \bottomrule
  \end{tabular}}
\end{table}

\begin{table}[!htbp]
  \centering
  \caption{MidiCaps instrument and timing metrics. Paired tests use 500 captions. Columns stratified by requested instrument count use 200 captions. The final three rows use 1,000 captions. $\ddagger$ marks the eight-step baseline, compared with reference consonance 0.866.}
  \label{tab:app_midicaps_scale}
  \vspace{2pt}
  \setlength{\tabcolsep}{3.0pt}
  \setlength{\aboverulesep}{0pt}\setlength{\belowrulesep}{0pt}
  \setlength{\extrarowheight}{1.2pt}\renewcommand{\arraystretch}{1.12}
  \scriptsize
  \resizebox{\textwidth}{!}{%
  \begin{tabular}{ll >{\columncolor{oacol}}r r r r r r r r r | ccc}
    \toprule
    \textbf{Eval Split} & \textbf{Model} & \oahdr{Batch Spd} & \textbf{CTS$\uparrow$} & \textbf{TBT$\uparrow$} & \textbf{CK$_{\mathrm{10s/full}}\!\uparrow$} & \textbf{CI$_{\mathrm{full}}\!\uparrow$} & \textbf{CI$_{\mathrm{Prec}}\!\uparrow$} & \textbf{CI$_{\mathrm{F1}}\!\uparrow$} & \textbf{CI$_{\mathrm{Jacc}}\!\uparrow$} & \textbf{SC / Cons} & \multicolumn{3}{c}{\textbf{Stratified F1 (1--2 / 3--4 / 5+ Inst)}} \\
    \midrule
    $N{=}500$ Paired & \textsc{Amadeus-S} ($T{=}8$) & 264 n/s & 95.40 & 73.00 & 55.4 / 61.4 & 26.00 & \best{82.21} & 73.44 & 62.41 & .971 / .942$^\ddagger$ & 91.0\% & 70.9\% & 68.4\% \\
    $N{=}500$ Paired & \textbf{\tshikuang{} ($T{=}1$)} & \best{3,487 n/s} & \best{97.40} & \best{79.60} & 54.8 / \second{67.4} & \best{70.20} & 75.75 & \best{78.44} & \best{69.08} & .970 / .856 & \best{91.0\%} & \best{84.1\%} & \best{74.6\%} \\
    $N{=}500$ Paired & \textbf{\tshikuang{} ($T{=}4$)} & 2,441 n/s & \best{97.40} & \best{79.60} & 53.4 / 64.6 & 60.40 & 77.63 & 78.07 & 68.04 & \best{.976} / \best{.866} & 89.6\% & \second{83.4\%} & \second{72.7\%} \\
    \emph{$N{=}500$ Paired $p$} & \emph{\tshikuang{} $T{=}1$ vs.\ \textsc{Amadeus-S}} & \emph{$13.2\times$} & \emph{$p{=}.006$} & \emph{$p{=}.0018$} & \emph{ns / $p{=}.021$} & \emph{$p{<}10^{-4}$} & \emph{---} & \emph{$p{<}10^{-4}$} & \emph{$p{<}10^{-4}$} & \emph{ns / GT=.866} & \multicolumn{3}{c}{\emph{(\textsc{Amadeus-S} $T{=}1$: 81.2 / 40.5 / 30.4\%)}} \\
    \midrule
    $N{=}1{,}000$ Full & \textbf{\tshikuang{} ($T{=}1$)} & \best{3,487 n/s} & 97.90 & 78.90 & 52.0 / 66.3 & \best{71.50} & 76.76 & 79.48 & \best{70.25} & .966 / .852 & \multicolumn{3}{l}{\emph{High-speed recall regime ($3.5\mathrm{k}$ n/s)}} \\
    $N{=}1{,}000$ Full & \textbf{\tshikuang{} ($T{=}2$)} & 3,431 n/s & 97.90 & 78.90 & \best{53.2} / \best{68.5} & 67.20 & 76.63 & 78.66 & 69.24 & .970 / .861 & \multicolumn{3}{l}{\emph{Two denoising steps}} \\
    $N{=}1{,}000$ Full & \textbf{\tshikuang{} ($T{=}4$)} & 2,441 n/s & 97.90 & 78.90 & 52.8 / 64.4 & 61.40 & \best{79.62} & \best{79.71} & 70.23 & \best{.973} / \best{.869} & \multicolumn{3}{l}{\emph{Four denoising steps}} \\
    \bottomrule
  \end{tabular}}
  \vspace{1pt}
\end{table}
\appsection{info}
We analyze the data distribution at a fixed grid shape and mask pattern. All variables are discrete and logarithms in this section are base two. $C$ contains the context common to both predictors, including any shared timing or plan information. $Y$ contains supplied attributes, and $U$ collects the remaining attributes. Conditioning on the same $C$ is essential when a task provides the reference note count. We suppress the slice index for clarity.

\subsection{Access to a supplied voice}
For a predictor $q$ given information $D$, its expected log loss decomposes as
\begin{equation}
 \mathbb E[-\log q(U\mid D)] =
 H(U\mid D)+\mathbb E_D D_{\mathrm{KL}}\big(P(U\mid D)\,\|\,q(U\mid D)\big).
\end{equation}
The minimum over unrestricted predictors is attained by the true conditional distribution. Comparing $D=C$ with $D=(C,Y)$ yields \cref{eq:visible}. The gain is positive precisely when $U$ and $Y$ are conditionally dependent given $C$. In a serial decoder this argument applies to predictions made before the supplied voice is visible. An autoregressive decoder with separate access to that voice can use the same information.

\subsection{Dependence left after conditioning}
For a product distribution $q(U\mid D)=\prod_j q_j(U_j\mid D)$, the expected loss is a sum of marginal losses, minimized by matching every conditional marginal. Subtracting the joint optimum gives
\begin{align}
 \inf_{\{q_j\}}\mathbb E\Big[-\log\prod_j q_j(U_j\mid D)\Big]-H(U\mid D)
 &=\sum_j H(U_j\mid D)-H(U\mid D)\\
 &=\sum_j I(U_j;U_{<j}\mid D).
\end{align}
The second equality follows from the entropy chain rule. It clarifies why cells drawn in the same pass can share a representation and still miss residual dependence. Once an earlier pass reveals values, subsequent passes can use them as inputs. The identity describes an optimal product predictor and gives no guarantee that any particular learned schedule recovers all of this dependence.

\subsection{What the harmonic plan contributes}
Write $C_0$ for the history and shared structural fields, $Z$ for the chord label, and $U$ for the notes. The uncertainty removed by observing the reference chord is $I(U;Z\mid C_0)$. Generating the chord itself also has a cost:
\begin{equation}
 H(Z\mid C_0)+H(U\mid C_0,Z)=H(U\mid C_0)+H(Z\mid U,C_0).
\end{equation}
The advantage of a sampled plan is representational. A single shared decision can induce dependence between parallel outputs after marginalization. For two cells that are conditionally independent given $C_0,Z$, the joint distribution is
\begin{equation}
 q(u_1,u_2\mid C_0)=\sum_z q(z\mid C_0)\,q(u_1\mid C_0,z)\,q(u_2\mid C_0,z).
\end{equation}
For example, two equally likely chord labels could select two distinct deterministic pitch pairs. After marginalization each pitch is uncertain, but the pair remains coordinated. Conversely, if several voicings remain possible for the same chord, the residual dependence in \cref{eq:tc} can persist. A full autoregressive chain can also represent the joint law. Our comparison concerns which inputs are visible and which draws can be made in parallel.

\begingroup
\setlength{\parskip}{3pt}
\subsection{Implementation details}
We quantize the score at 12 ticks per quarter note on SOD and four elsewhere. A slice holds up to 16 notes. We break pitch ties by instrument and duration. The previous-note term in \cref{eq:memory} includes rows zero through $K_{t-1}-1$. Padding is excluded from pooling, cross-attention, and the loss. The noise level is drawn per slice and the normalization in \cref{eq:diff} spans the masked cells in the minibatch.

\appsection{controls}
The quantitative results in \cref{tab:zeroshot} and examples in \cref{fig:examples} illustrate how the same interface accepts different kinds of information. A locked voice leaves the harmony open. A chord sequence constrains harmony while allowing the model to choose the voicing. A restricted instrument set specifies a palette while leaving pitches free. On SOD, four-step generation with one correction pass places 73.4\% of evaluated notes in the requested triad and 95.5\% in its scale. This task rewards adherence directly, whereas overlap measures similarity to the corpus.

\appsection{listening}
We include all 47 complete submissions without exclusions. The interface concealed system identities behind opaque clip identifiers and randomized presentation order. Each excerpt lasted 22 seconds, with a common soundfont and a target loudness of $-16$ LUFS. The interface required at least five seconds of playback per excerpt. We report repeated judgments over shared stimuli by submission. \Cref{tab:rows} lists every overall rating, caption choice and bass preference used in the main comparison.

\textbf{Unconditional generation.}
Each submission rated two randomly drawn excerpts per system on five-point scales for harmony, coherence, orchestration, and overall quality. We average the overall item directly across the 94 ratings per system. The reference recordings use the same rendering pipeline as generated scores.

\textbf{Text-to-music.}
Each submission covered four randomly drawn prompts from a pool of ten. For each prompt, listeners rated three renditions for alignment and musical quality, then selected the one that best combined both criteria. One-step \tshikuang{} received the most first choices on six of the ten prompts. Each judgment contributes one vote to the pooled shares in \cref{tab:listeners}.

\textbf{Bass harmonization.}
Each submission compared four randomly drawn pairs from eight bass lines. Both arrangements shared the same bass. Listeners assessed the harmony and coherence of the upper parts and could report a tie. The unconditional share of votes for \shikuang{} is $81/188$. Among the 137 judgments expressing a preference, the share is $81/137=59.1\%$.

\appsection{judges}
We asked three audio models to evaluate the same 22-second excerpts used in the listening study. Each model received 86 requests with system identities hidden. The 40 individual ratings cover eight excerpts per system. For each of ten captions, we cyclically rotated three renditions so each appeared once in each position. For each of eight bass lines, we presented both orders of the same two arrangements. These repetitions measure sensitivity to presentation order and do not increase the number of distinct musical examples.

\textbf{Sensitivity to presentation order.}
Neon retained its choice across all rotations for seven of ten captions. Qwen and GPT selected one-step \tshikuang{} equally often, yet their choices persisted across all three rotations for one and nine captions, respectively. On bass harmonization, Qwen selected the first position in 15 of 16 presentations. Reversing the order left one stable choice. Gemini and GPT retained seven and five stable choices, respectively, favoring \shikuang{} on five and four. We report unresolved pairs separately from listener-declared ties because a reversal need not indicate indifference. For $n$ examples with $k$ orders, let $y_{ij}$ be the selected system and $a_{ij}$ its slot. Consistency is $S_k=n^{-1}\sum_i\mathbf1\{y_{i1}=\cdots=y_{ik}\}$ and slot frequency is $F_a=(nk)^{-1}\sum_{ij}\mathbf1\{a_{ij}=a\}$.

\textbf{Model identifiers.}
We use the identifiers in the evaluation logs. The Neon run is labeled Gemini Neon in the study records. The GPT-6.3 Astra run used low reasoning effort. The Qwen run used the Thinker component at temperature zero.
\endgroup

\clearpage
\begin{table}[!htbp]
\centering\footnotesize
\caption{\textbf{Individual responses underlying the human column of \cref{tab:listeners}.} Each row represents one complete submission in shuffled order. A shows two overall scores per system, sorted within each cell (e.g., 35 means 3 and 5). B and C index the ten captions and eight bass lines. A dash marks an unassigned item and T an explicit tie.}
\label{tab:rows}
\renewcommand{\arraystretch}{1.04}
\begin{tabular*}{\linewidth}{@{\extracolsep{\fill}}l*{23}{c}@{}}
\toprule
 & \multicolumn{5}{c}{A. Overall ratings} & \multicolumn{10}{c}{B. First choice by caption} & \multicolumn{8}{c}{C. Preference by bass line}\\
\cmidrule(lr){2-6}\cmidrule(lr){7-16}\cmidrule(lr){17-24}
ID & Ref & S1 & S4 & R & A1 & 1 & 2 & 3 & 4 & 5 & 6 & 7 & 8 & 9 & 10 & 1 & 2 & 3 & 4 & 5 & 6 & 7 & 8\\
\midrule
01 & 44 & 44 & 44 & 44 & 34 & - & 8 & - & 8 & S & S & - & - & - & - & - & - & T & - & T & R & - & S\\
02 & 44 & 34 & 33 & 44 & 22 & - & - & S & S & - & - & 8 & - & S & - & - & - & S & S & - & R & - & S\\
03 & 34 & 34 & 23 & 44 & 23 & - & 1 & S & - & 8 & - & - & - & 8 & - & - & - & S & R & T & - & S & -\\
04 & 44 & 34 & 33 & 34 & 22 & - & - & - & S & - & 8 & 8 & - & S & - & S & R & - & - & - & R & - & S\\
05 & 44 & 35 & 44 & 34 & 34 & S & 8 & 8 & - & - & - & S & - & - & - & - & R & R & - & - & T & - & R\\
06 & 55 & 55 & 34 & 34 & 35 & 8 & - & - & - & - & 8 & S & 1 & - & - & R & - & R & - & T & T & - & -\\
07 & 44 & 44 & 45 & 45 & 44 & - & 1 & - & S & S & - & - & - & - & 8 & R & S & S & - & T & - & - & -\\
08 & 35 & 35 & 44 & 33 & 23 & S & - & S & - & - & - & - & - & S & 8 & R & S & - & S & T & - & - & -\\
09 & 55 & 55 & 14 & 25 & 11 & - & 1 & - & S & - & - & - & - & S & 8 & R & - & - & S & - & - & S & R\\
10 & 55 & 55 & 55 & 55 & 35 & - & - & S & S & - & 1 & - & - & - & 8 & - & S & - & T & R & - & R & -\\
\addlinespace[2pt]
11 & 33 & 44 & 34 & 44 & 44 & 8 & - & 8 & - & S & - & - & - & S & - & - & S & - & T & S & R & - & -\\
12 & 44 & 45 & 34 & 44 & 35 & - & - & - & 8 & S & 1 & - & - & - & S & S & - & - & - & S & T & - & R\\
13 & 55 & 55 & 55 & 55 & 55 & S & - & - & 1 & - & - & - & - & S & S & - & T & - & T & - & R & - & S\\
14 & 24 & 22 & 34 & 33 & 12 & - & - & - & - & - & 8 & - & 8 & S & 8 & - & - & - & S & T & R & - & R\\
15 & 35 & 45 & 34 & 44 & 34 & - & - & - & 8 & S & - & - & 8 & - & S & - & S & - & T & - & S & S & -\\
16 & 55 & 55 & 55 & 55 & 34 & - & - & S & - & S & 8 & - & 8 & - & - & S & T & R & - & - & - & - & T\\
17 & 44 & 34 & 45 & 24 & 22 & S & S & - & - & - & - & 8 & 8 & - & - & S & R & - & S & - & - & S & -\\
18 & 34 & 34 & 45 & 24 & 23 & - & S & S & - & - & 8 & 8 & - & - & - & - & - & S & - & R & - & R & R\\
19 & 34 & 34 & 44 & 44 & 44 & - & - & - & - & S & 8 & 1 & - & - & 8 & S & - & - & - & R & T & - & S\\
20 & 44 & 24 & 34 & 23 & 12 & S & - & S & S & S & - & - & - & - & - & - & S & - & S & T & - & S & -\\
\addlinespace[2pt]
21 & 55 & 55 & 55 & 45 & 55 & - & 1 & - & - & - & 1 & - & S & 8 & - & - & T & - & - & - & T & T & T\\
22 & 34 & 45 & 34 & 34 & 22 & - & S & - & S & S & - & 8 & - & - & - & S & - & S & - & - & R & - & R\\
23 & 24 & 24 & 33 & 34 & 22 & S & 8 & - & - & - & - & 8 & 8 & - & - & - & - & T & R & - & R & R & -\\
24 & 55 & 55 & 55 & 55 & 55 & S & - & - & S & S & - & - & - & - & 1 & - & - & R & - & T & S & - & S\\
25 & 44 & 45 & 35 & 44 & 22 & S & - & - & S & - & - & - & - & S & 8 & - & - & S & S & - & S & S & -\\
26 & 55 & 55 & 55 & 55 & 55 & - & S & - & 8 & - & - & - & - & 1 & S & - & - & - & S & R & S & R & -\\
27 & 23 & 24 & 24 & 23 & 11 & - & 1 & S & - & S & 8 & - & - & - & - & - & S & - & - & - & T & S & S\\
28 & 55 & 55 & 55 & 55 & 55 & S & S & S & - & - & - & - & - & 8 & - & - & - & T & - & - & T & T & T\\
29 & 44 & 44 & 44 & 44 & 44 & - & S & - & - & 8 & - & 8 & - & 8 & - & - & T & - & S & R & - & R & -\\
30 & 44 & 34 & 34 & 33 & 22 & - & - & - & S & S & - & 8 & - & S & - & S & R & - & - & - & - & S & R\\
\addlinespace[2pt]
31 & 44 & 44 & 45 & 44 & 22 & - & S & - & - & - & S & 8 & - & - & 8 & - & - & R & - & S & - & S & S\\
32 & 23 & 33 & 33 & 24 & 34 & - & - & - & 8 & S & - & 1 & S & - & - & T & - & - & S & - & R & T & -\\
33 & 45 & 44 & 34 & 35 & 13 & - & - & S & - & 8 & - & 8 & - & 8 & - & S & S & - & R & - & - & S & -\\
34 & 45 & 34 & 34 & 24 & 23 & S & - & - & - & - & - & 8 & 8 & S & - & S & - & S & S & S & - & - & -\\
35 & 55 & 15 & 44 & 14 & 11 & S & - & - & S & - & - & - & 8 & S & - & S & - & - & S & T & - & R & -\\
36 & 45 & 45 & 44 & 34 & 45 & - & - & 1 & 8 & S & - & S & - & - & - & T & T & - & R & - & - & - & T\\
37 & 45 & 45 & 44 & 34 & 34 & S & 8 & - & 8 & - & - & S & - & - & - & - & - & S & R & R & - & T & -\\
38 & 33 & 23 & 34 & 33 & 35 & - & - & S & - & S & - & - & 8 & - & 8 & T & T & - & - & R & - & - & T\\
39 & 55 & 55 & 55 & 55 & 55 & S & - & S & 1 & - & - & S & - & - & - & T & - & - & R & - & - & R & S\\
40 & 34 & 45 & 44 & 34 & 33 & S & - & 8 & - & S & - & - & - & S & - & - & - & S & - & T & T & S & -\\
\addlinespace[2pt]
41 & 55 & 55 & 45 & 55 & 44 & - & S & - & - & - & 8 & - & 8 & 8 & - & - & - & T & - & S & R & T & -\\
42 & 34 & 44 & 44 & 44 & 44 & - & - & - & 8 & - & S & S & 1 & - & - & S & - & - & S & S & - & R & -\\
43 & 44 & 44 & 35 & 34 & 23 & S & S & - & - & - & - & - & - & S & 8 & - & - & R & S & S & - & - & S\\
44 & 44 & 34 & 45 & 45 & 33 & - & 8 & - & S & - & - & 1 & - & - & S & R & - & R & - & S & T & - & -\\
45 & 33 & 34 & 34 & 34 & 33 & 8 & - & - & 1 & - & - & 1 & 1 & - & - & S & S & - & - & T & - & S & -\\
46 & 55 & 55 & 45 & 55 & 55 & - & - & - & - & - & 8 & - & 8 & S & 8 & - & - & - & R & T & R & - & T\\
47 & 34 & 34 & 44 & 44 & 23 & S & 8 & - & - & - & - & 8 & 8 & - & - & S & S & - & S & - & T & - & -\\
\bottomrule
\end{tabular*}
\par\smallskip\raggedright
\textbf{A.} Ref denotes reference music, S1 and S4 denote one- and four-pass \shikuang{}, R denotes REMI and A1 denotes one-pass Amadeus. \textbf{B.} S denotes one-pass \tshikuang{}. The codes 8 and 1 denote eight- and one-pass Amadeus-S. \textbf{C.} S denotes four-pass \shikuang{} and R denotes serial inner AR.
\end{table}

\begin{figure}[!htbp]
  \centering
  \includegraphics[width=0.56\textwidth]{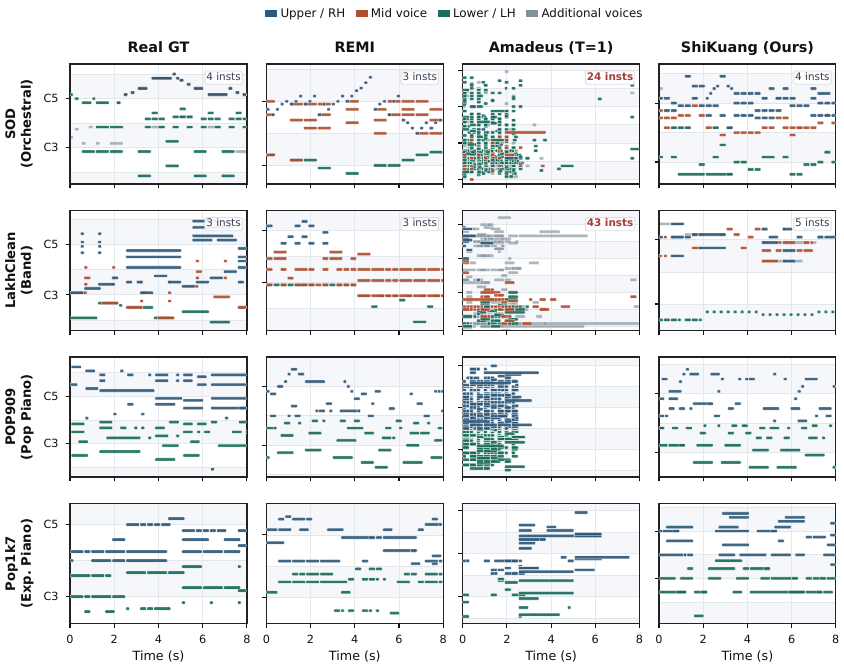}
  \caption{\textbf{Additional unconditional piano-roll gallery across all four corpora (Set II, independent seeds).} Eight-second excerpts comparing validation music (\emph{Real GT}), REMI, \amadeusfix{} ($T{=}1$), and \shikuang{} on completely distinct pieces from \cref{fig:app_uncond}. One-step \amadeusfix{} again exhibits severe instrument scatter (24 instruments on SOD, 43 on LakhClean) and dense vertical polyphonic bursts followed by stalls (POP909, Pop1k7), whereas \shikuang{} sustains clean four- and five-instrument multi-voice counterpoint (0.96 consonance on both SOD and LakhClean) and balanced two-hand piano phrasing.}
\label{fig:app_uncond_set2}
\par\smallskip
  \includegraphics[width=0.56\textwidth]{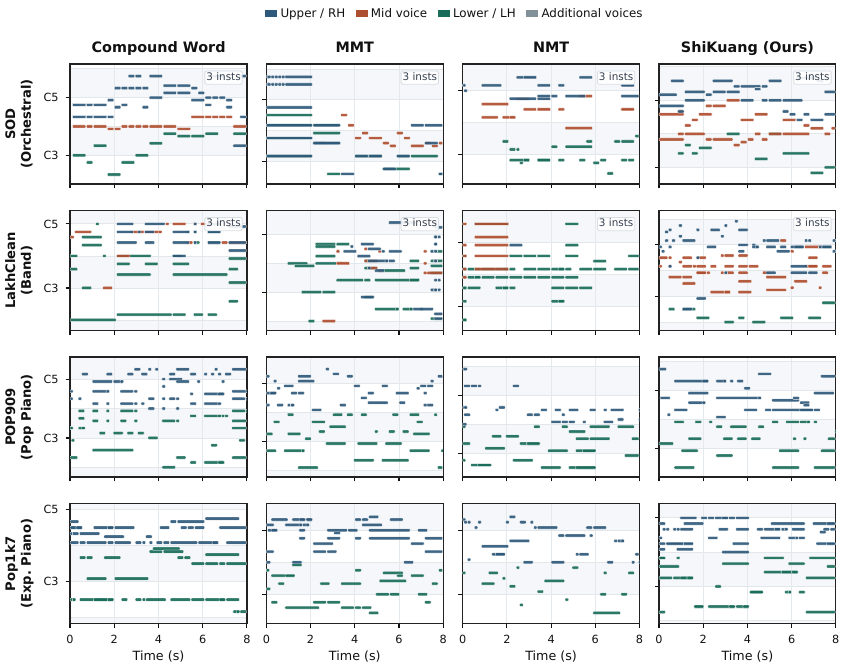}
  \caption{\textbf{Unconditional piano-roll comparison against Compound Word, MMT, and NMT across all four corpora.} Eight-second excerpts pairing \shikuang{} against the remaining three baselines in \cref{tab:grandslam}. MMT exhibits rigid chord slabs on SOD and delayed mid-register clustering on LakhClean, while NMT produces repetitive horizontal patterns on LakhClean and sparse piano texture on Pop1k7. \shikuang{} maintains layered voice separation across orchestral and band scores and lyrical two-hand density on both piano corpora.}
  \label{fig:app_uncond_baselines}
\end{figure}

\begin{figure}[p]
  \centering
  \includegraphics[width=0.66\textwidth]{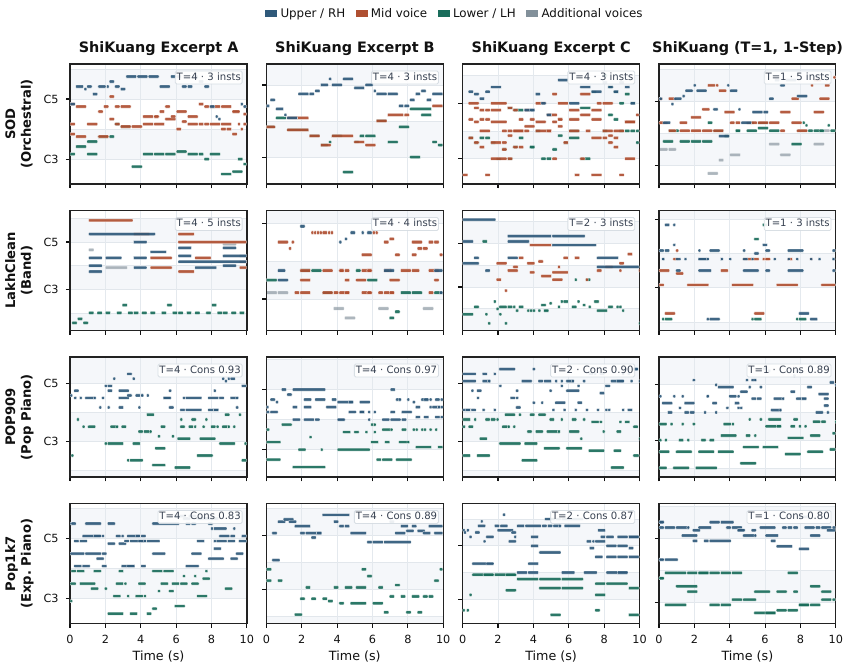}
  \caption{\textbf{Extended 16-sample \shikuang{} diversity and decoding-budget showcase across all four corpora.} Ten-second ($\sim$5-bar) excerpts drawn from independent seeds across four-step ($T{=}4$), two-step ($T{=}2$), and single-step ($T{=}1$) parallel diffusion; corner badges report budget and active instrument count (multi-track) or window consonance (piano). Even single-step \shikuang{} ($T{=}1$, rightmost column) preserves disciplined ensemble counts (3--5 instruments), clear voice registers, and smooth multi-bar piano phrasing (0.80--0.89 consonance).}
\label{fig:app_shikuang_diversity}
\par\medskip
  \includegraphics[width=0.72\textwidth]{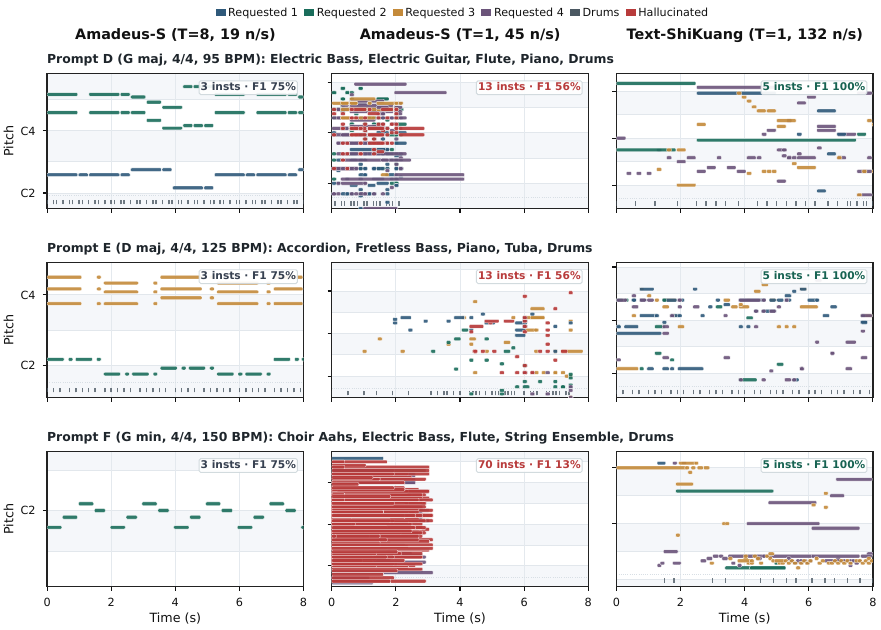}
  \caption{\textbf{Additional paired held-out Text-to-MIDI generations on unseen MidiCaps prompts (Set II).} Eight-second active excerpts across three additional unseen five-instrument test captions comparing \textsc{Amadeus-S} ($T{=}8$ and $T{=}1$) against \tshikuang{} ($T{=}1$). \textsc{Amadeus-S} ($T{=}8$) drops two requested instruments on every prompt (75\% F1) and collapses to a single monophonic line on Prompt F, while one-step \textsc{Amadeus-S} ($T{=}1$) hallucinates 13--70 unrequested tracks (crimson). One-step \tshikuang{} achieves 100\% instrument F1 across all three prompts with zero hallucinated tracks.}
  \label{fig:app_midicaps_set2}
\end{figure}

\clearpage
\appsection{galleries}
To complement \cref{fig:app_uncond,fig:app_midicaps}, this section presents four additional piano-roll galleries drawn from independent sampling seeds with no excerpt repeated across figures: a second four-corpus comparison against validation music, REMI, and \amadeusfix{} (\cref{fig:app_uncond_set2}); a direct comparison against the remaining three baselines from \cref{tab:grandslam}---Compound Word, MMT, and NMT (\cref{fig:app_uncond_baselines}); a 16-sample \shikuang{} diversity gallery spanning ten-second excerpts and decoding budgets down to single-step $T{=}1$ (\cref{fig:app_shikuang_diversity}); and three additional held-out MidiCaps prompts (\cref{fig:app_midicaps_set2}).

\end{document}